\documentclass[lettersize,journal]{IEEEtran}
\usepackage[T1]{fontenc}
\usepackage{amsmath,amssymb,amsfonts}
\usepackage{graphicx}
\usepackage{bm,mathtools}
\usepackage{array,booktabs,multirow}
\usepackage{amsthm}
\usepackage{cite}
\usepackage{url}
\begin{document}
\title{Two-Dimensional DOA Estimation Using a Spatially Distributed Polarization Sensitive Array}
\author{Muran Guo, Ping Ni, Shengkai Ren, and Xiao Liang %
\thanks{The work of M. Guo was supported by the Natural Science Foundation of Heilongjiang Province of China under Grant No. YQ2026F010. (Corresponding author: S. Ren, e-mail: ren\_shengkai@hrbeu.edu.cn)}%
\thanks{M. Guo, P. Ni and S. Ren are with the College of Information and Communication Engineering, Harbin Engineering University, Harbin 150001, China.}%
\thanks{M. Guo is also with the AVIC United Technology Center for Electromagnetic Spectrum Collaborative Detection and Intelligent Cognition, Harbin 150001, China. }%
\thanks{S. Ren is also with the Beijing Institute of Remote Sensing Equipment, Beijing, 100854, China.}%
\thanks{X. Liang is with the State Radio Monitoring Center Harbin Monitoring Station, Harbin 150010, China. }%

}
\maketitle

\begin{abstract}
Polarization sensitive arrays are widely used in direction-of-arrival (DOA) estimation, since polarization information can provide additional performance gains. However, the physical array aperture is severely constrained on unmanned platforms, such as unmanned aerial vehicles (UAVs). Motivated by cooperative sensing in UAV-assisted Internet of Things (IoT) networks, this paper investigates a spatially distributed polarization sensitive array consisting of multiple spatially separated and non-coplanar circular subarrays. The received data are jointly processed in a common coordinate frame to exploit the enlarged effective aperture while preserving a compact antenna installation size on each platform. The constructed unified receiving model accounts for propagation phases, subarray-center translations, and three-dimensional orientations. A normalized rank-reduced MUSIC criterion is employed to estimate the angular parameters while eliminating polarization variables from the spatial search. Furthermore, a geometry-explicit stochastic Cram\'er-Rao bound (CRB) is derived, where the coupling between DOA and unknown polarization parameters is explicitly considered. Based on the derived CRB, a constrained optimization problem is formulated to design the geometry of the proposed distributed polarization sensitive array, and particle swarm optimization (PSO) is adopted to search for suitable subarray positions and orientations. Overall, this paper establishes a systematic framework for analyzing and designing spatially distributed polarization sensitive arrays for cooperative sensing under local platform size constraints. Numerical simulations are conducted to validate the improved estimation performance of the proposed framework.
\end{abstract}


\section{INTRODUCTION}
With the rapid development of the Internet of Things (IoT) and unmanned aerial vehicles (UAVs), distributed cooperative systems have been widely deployed in smart transportation, electromagnetic spectrum monitoring, and integrated sensing and communication (ISAC) networks~\cite{Zhou2024JIOT,Park2025JIOT,Naoumi2024}. In these distributed IoT applications, direction-of-arrival (DOA) estimation plays a critical role in emitter localization, target tracking, and spatial situational awareness~\cite{Li2022JIOT,Tian2022JIOT,Liu2023}. However, individual unmanned platforms such as small UAVs face severe constraints on payload, power, and physical space, which fundamentally restrict the antenna aperture and degrade angular resolution. Consequently, there is an urgent demand for cooperative direction-finding architectures that achieve high estimation accuracy and fine spatial resolution across distributed IoT nodes while maintaining a limited antenna size on each platform.

Extensive efforts have been devoted to improving DOA estimation performance under practical hardware and aperture limitations, including sparse and compressive arrays~\cite{Wang2023,Guo2026,Guo2025}. Unlike traditional scalar arrays, polarization sensitive arrays exploit both spatial and polarization diversity to enhance direction-finding accuracy and enable joint angle and polarization estimation~\cite{Li1991,Wong2017,Friedlander2019,Qiu2021}. To reduce the heavy computational burden of four-dimensional spectral searching in the polarization MUSIC algorithm, dimension-reduction methods have been developed to decouple angular and polarization searches via subspace processing or Rayleigh-Ritz formulations~\cite{Zhang2014,WangDR2014}. Nevertheless, single-platform polarization sensitive arrays remain bounded by local physical aperture constraints on compact IoT platforms.

To overcome local aperture limits, distributed DOA estimation deploys multiple small-aperture subarrays across separated platforms and jointly processes their measurements to achieve equivalent aperture extension and enhanced angular resolution~\cite{See2003,Li2025,Gao2025,Guo2025b}. Distributed vector-sensor realizations and spatially spread polarization sensitive arrays, such as sparse dipole/loop compositions and crossed-dipole configurations, have further demonstrated that combining spatial separation with polarized measurements significantly improves direction-finding performance~\cite{Monte2007,Yuan2014,Zheng2018}. Recently, distributed array processing has been extended to nonparallel subarray configurations with arbitrary three-dimensional orientations~\cite{Zhang2024}. However, most existing distributed schemes either consider scalar sensors or assume constrained configurations, such as coplanar or parallel ones, leaving non-coplanar polarization sensitive subarrays with arbitrary three-dimensional attitudes and systematic geometry optimization underexplored.

\textit{Motivations:} For UAV-assisted IoT cooperative sensing, a critical design challenge is how to fully exploit the spatial baselines, three-dimensional attitudes, and polarization diversity of multiple conformal subarrays under strict physical installation constraints. In our preliminary conference work~\cite{Ni2025}, we introduced a spatially distributed polarization sensitive array architecture and validated the feasibility of aperture extension via distributed subarray deployment. However, that preliminary study relied on full-dimensional MUSIC spectrum searching, which suffers from prohibitive computational complexity, and lacked both closed-form theoretical performance analysis and principled array geometry optimization. These limitations motivate us to establish a unified framework for spatially distributed polarization sensitive arrays, including the receiving model, low-complexity estimator, geometry-explicit theoretical bound, and constrained deployment optimization strategy.

\textit{Contributions:} Building upon~\cite{Ni2025}, this paper presents a systematic framework for analyzing and designing spatially distributed polarization sensitive arrays. The main contributions are summarized as follows:

(a) A unified receiving model is formulated that separates propagation phases from receiving-axis projections while incorporating subarray-center translations and three-dimensional attitudes. A normalized rank-reduced two-dimensional MUSIC criterion is then applied to eliminate polarization variables from the spatial search and provide a consistent estimator across array geometries.

(b) A geometry-explicit stochastic Cram\'er-Rao bound (CRB) is derived under known diagonal source covariance and noise variance. The full Fisher information matrix (FIM) retains the coupling between DOA and unknown polarization parameters, enabling theoretical evaluation of baseline and attitude effects.

(c) Based on the derived CRB, a constrained geometry optimization problem is formulated to optimize the inter-subarray baseline direction and three-dimensional subarray attitudes under fixed local subarray apertures, and a particle swarm optimization (PSO) algorithm is employed to search for feasible high-accuracy configurations.

The remainder of this paper is organized as follows. Section~\ref{sec:signal_model} establishes the signal receiving model for the spatially distributed polarization sensitive array. Section~\ref{sec:music} presents the coordinate unification preprocessing and the normalized rank-reduced MUSIC algorithm. Section~\ref{sec:performance} derives the closed-form stochastic CRB and formulates the PSO-based geometry optimization strategy. Section~\ref{sec:simulation} provides numerical simulation results to validate the proposed framework. Finally, Section~\ref{sec:conclusion} concludes this paper.

\section{DISTRIBUTED POLARIZATION SENSITIVE ARRAY}
\label{sec:signal_model}

\begin{figure}[!t]
	\centering
	\includegraphics[width=0.62\linewidth]{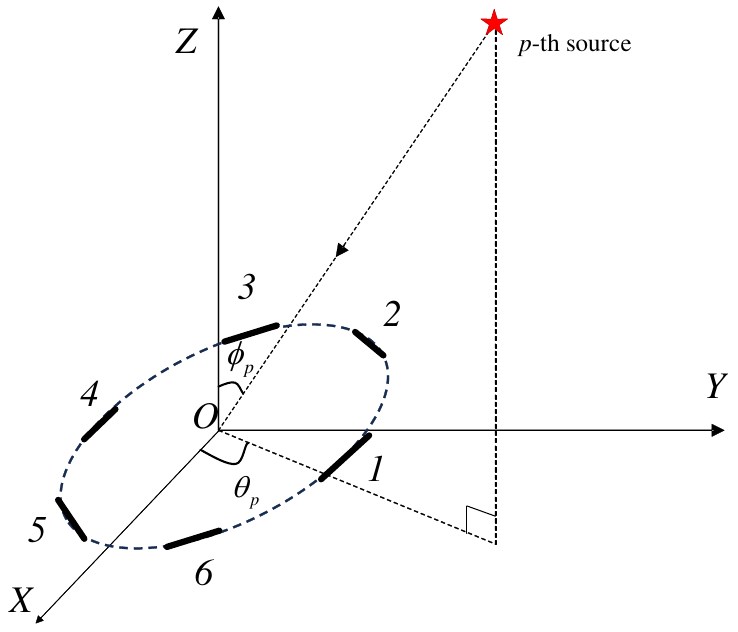}
	\caption{Array model of a six-element uniform conformal array.}
	\label{fig:array-model}
\end{figure}

Conformal antennas are well suited to the limited installation space on each UAV platform, and the central space can be reserved for other types of sensors, such as active radar or electro-optical sensors. Thus, we consider a conformal array as the receiving array in this paper. Each antenna element is a dipole mounted tangentially to the antenna panel in the same plane. Consequently, the conformal array is modeled as a circular diversely polarized array. Fig.~\ref{fig:array-model} illustrates an example of a uniform circular conformal array with six elements.

Assume that a single-platform conformal array consists of $N$ antennas. In the far field, $P$ mutually uncorrelated narrowband signals with wavelength $\lambda$ impinge upon the array. The receiver noise is modeled as additive white Gaussian noise. Let $\theta_p$ and $\phi_p$ denote the azimuth and elevation angles of the $p$-th source, respectively, with $p = 1,2,\ldots,P$, as shown in Fig.~\ref{fig:array-model}, where $\theta_p\in[-\pi,\pi)$ is measured in the $x$-$y$ plane from the positive $x$-axis toward the positive $y$-axis, and $\phi_p\in[0,\pi/2]$ is measured from the positive $z$-axis. In addition, the polarization parameters, i.e., the auxiliary polarization angle and polarization phase difference, of the $p$-th source are denoted by $\gamma_p\in[0,\pi/2]$ and $\eta_p\in[-\pi,\pi)$, respectively. Thus, the received signal vector is expressed as
\begin{equation}
  \bm{x}(t)
  =
  \sum_{p=1}^{P}
  \bm{a}_{\theta_p,\phi_p, \gamma_p,\eta_p}s_p(t)  + \bm{n}(t)
  =
  \bm{A}\bm{s}(t)  +  \bm{n}(t),
  \label{eq:received-signal}
\end{equation}
where $\bm{s}(t)=[s_1(t),\ldots,s_P(t)]^{\mathrm T}$ is the zero-mean stochastic source signal vector, with $(\cdot)^{\mathrm T}$, $(\cdot)^{\mathrm H}$, and $(\cdot)^*$ denoting the transpose, conjugate transpose, and complex conjugate, respectively. Under the mutual uncorrelatedness assumption, $\mathbb{E}[s_p(t)s_q^*(t)]=0$ for $p\ne q$, where $\mathbb{E}[\cdot]$ denotes statistical expectation. Accordingly, the source covariance matrix is given by $\bm{R}_s=\mathbb{E}[\bm{s}(t)\bm{s}^{\mathrm H}(t)] =\operatorname{diag}(\bm{p}_s)$, where $\operatorname{diag}(\cdot)$ constructs a diagonal matrix from its vector argument, and $\bm{p}_s=[\sigma_{s,1}^2,\ldots,\sigma_{s,P}^2]^{\mathrm T}$ represents the source powers. In addition, $\bm{n}(t)\sim\mathcal{CN}(\bm{0},\sigma^2\bm{I}_N)$ denotes the $N$-dimensional additive complex white Gaussian noise vector with variance $\sigma^2$, independent of $\bm{s}(t)$, where $\bm{I}_N$ is the $N\times N$ identity matrix. The array manifold matrix $\bm{A}\in\mathbb{C}^{N\times P}$ is

\begin{equation}
  \bm{A}
  =
  \begin{bmatrix}
    \bm{a}_{\theta_1,\phi_1,\gamma_1,\eta_1} &
    \bm{a}_{\theta_2,\phi_2,\gamma_2,\eta_2} &
    \cdots &
    \bm{a}_{\theta_P,\phi_P,\gamma_P,\eta_P}
  \end{bmatrix},
  \label{eq:steering-matrix}
\end{equation}
where $\bm{a}_{\theta_p,\phi_p, \gamma_p,\eta_p}$ denotes the steering vector corresponding to the $p$-th incident signal, expressed as
\begin{equation}
  \bm{a}_{\theta_p,\phi_p,\gamma_p,\eta_p}
  =
  \bm{\Upsilon}_{\theta_p,\phi_p}
  \bm{\Psi}_{\theta_p,\phi_p,\gamma_p,\eta_p}.
  \label{eq:steering-vector-decomposition}
\end{equation}
Hereby, $\bm{\Upsilon}_{\theta_p,\phi_p}$ represents the response matrix associated with the receiving array, whereas $\bm{\Psi}_{\theta_p,\phi_p,\gamma_p,\eta_p}$ denotes the polarization component of the $p$-th source projected along its propagation path.

The matrix $\bm{\Upsilon}_{\theta_p,\phi_p}$ is further decomposed as
\begin{equation}
  \begin{aligned}
    \bm{\Upsilon}_{\theta_p,\phi_p}
    &=
    \begin{bmatrix}
      u_{p,1} & 0       & \cdots & 0 \\
      0       & u_{p,2} & \cdots & 0 \\
      \vdots  & \vdots  & \ddots & \vdots \\
      0       & 0       & \cdots & u_{p,N}
    \end{bmatrix}
    \bm{B} \\
    &=
    \bm{U}_{\theta_p,\phi_p}\bm{B},
  \end{aligned}
  \label{eq:spatial-polarization-matrix}
\end{equation}
where $\bm{U}_{\theta_p,\phi_p}\in\mathbb{C}^{N\times N}$ is a diagonal matrix representing the spatial phase structure of the $p$-th source. The $n$-th diagonal element of $\bm{U}_{\theta_p,\phi_p}$ is given by
\begin{equation}
  u_{p,n}=\mathrm{e}^{-\mathrm{j}k_0
  \bm{r}_n^{\mathrm T}\bm{q}_p},
  \label{eq:spatial-phase-factor}
\end{equation}
where $\mathrm{j}$ is the imaginary unit, $k_0=2\pi/\lambda$ is the wavenumber, $\bm{r}_n\in\mathbb{R}^3$ is the global position of the $n$-th antenna, and $\bm{q}_p\in\mathbb{R}^3$ is the unit arrival-direction vector of the $p$-th source, defined as
\begin{equation}
\bm{q}_p=
\begin{bmatrix}
	\sin\phi_p\cos\theta_p\\
	\sin\phi_p\sin\theta_p\\
	\cos\phi_p
\end{bmatrix}.
\end{equation}

The $N\times 2$ matrix $\bm{B}$ is referred to as the array polarization sensitive matrix, expressed as
\begin{equation}
  \bm{B}  =
  \begin{bmatrix}
    \bm{B}_1 &
    \bm{B}_2 &
    \cdots &
    \bm{B}_N
  \end{bmatrix}^{\mathrm{T}},
  \label{eq:polarization-sensitive-matrix}
\end{equation}
where
\begin{equation}
  \bm{B}_l  =
  \begin{bmatrix}
    \cos\alpha_l &
    \sin\alpha_l
  \end{bmatrix}^{\mathrm{T}}.
  \label{eq:polarization-manifold-vector}
\end{equation}
Here, $\bm{B}_l$ with $l=1,\ldots,N$ specifies the local electric-field sensitive axis of the $l$-th receiving element, and $\alpha_l$ is its orientation angle in the local $x$-$y$ plane. 

On the other hand, $\bm{\Psi}_{\theta_p,\phi_p,\gamma_p,\eta_p}$ is referred to as the joint polarization-angle manifold vector of the $p$-th signal, which is independent of the spatial positions of the array elements. Since the conformal array considered here responds to the local \(x\)- and \(y\)-directed electric-field components, only the first two electric-field rows of the full field mapping are retained. Accordingly, the joint polarization-angle manifold vector is expressed as
\begin{equation}
  \begin{aligned}
    \bm{\Psi}_{\theta_p,\phi_p,\gamma_p,\eta_p}
    &=
    \begin{bmatrix}
      -\sin\theta_p&\cos\phi_p\cos\theta_p\\
      \cos\theta_p&\cos\phi_p\sin\theta_p
    \end{bmatrix}
    \bm{h}_{\gamma_p,\eta_p}\\
    &=\bm{\Xi}_{\theta_p,\phi_p}\bm{h}_{\gamma_p,\eta_p},
  \end{aligned}
  \label{eq:joint-polarization-angle-manifold}
\end{equation}
where $\bm{\Xi}_{\theta_p,\phi_p}\in\mathbb{R}^{2\times 2}$ is the angular electric-field projection matrix, and
\begin{equation}
  \bm{h}_{\gamma_p,\eta_p}
  =
  \begin{bmatrix}
    \cos\gamma_p
    &
    \sin\gamma_p\,\mathrm{e}^{\mathrm{j}\eta_p}
  \end{bmatrix}^{\mathrm{T}}
  \label{eq:polarization-vector}
\end{equation}
is the polarization vector of the $p$-th signal, characterizing the polarization state of the emitted signal. To summarize, the steering vector of the conformal array associated with the $p$-th signal is given by
\begin{equation}
    \bm{a}_p = 
    \bm{a}_ {  \theta_p,\phi_p,\gamma_p,\eta_p}  =
  \bm{U}_{\theta_p,\phi_p}
  \bm{B}
  \bm{\Xi}_{\theta_p,\phi_p}
  \bm{h}_{\gamma_p,\eta_p}.
  \label{eq:complete-steering-vector}
\end{equation}

\begin{figure}[!t]
\centering
\includegraphics[width=0.85\linewidth]{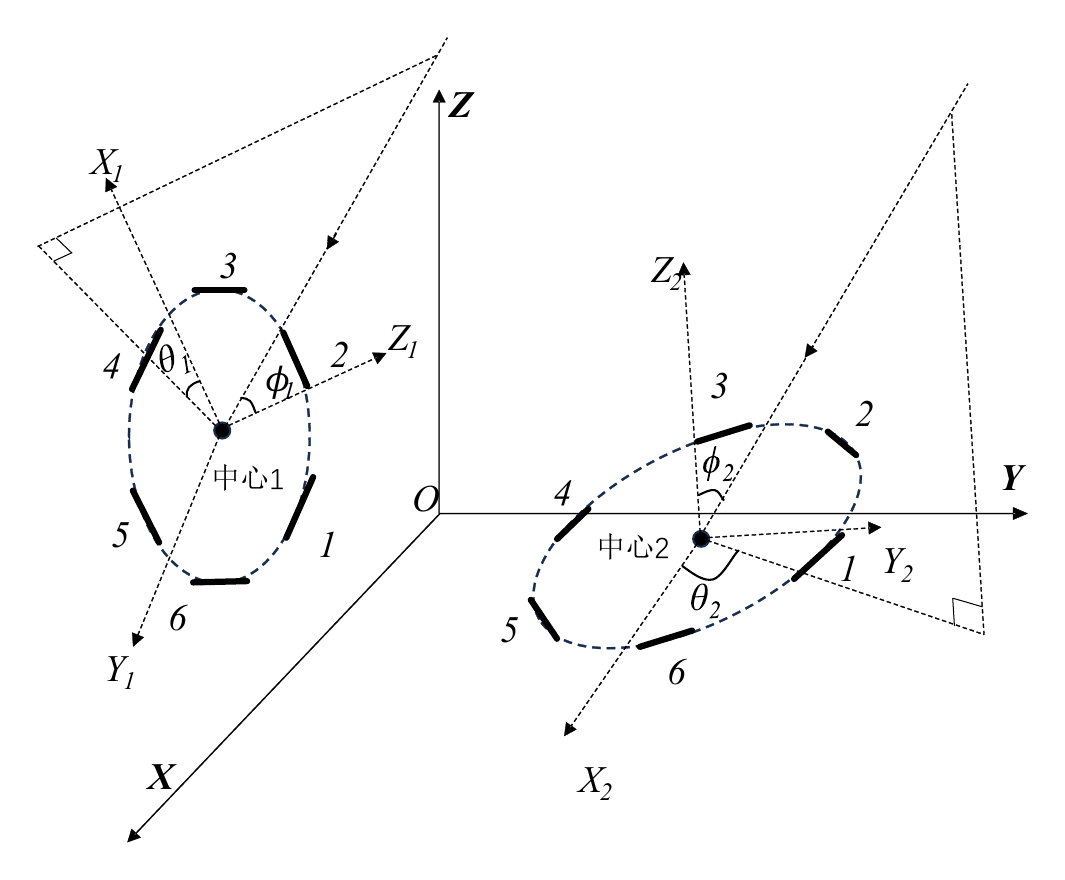}
\caption{Distributed polarization sensitive array model.}
\label{fig:distributed-array-model}
\end{figure}

In this paper, we consider a spatially distributed polarization sensitive array architecture comprising $M$ non-coplanar uniform circular subarrays for signal receiving and DOA estimation. Each subarray consists of $K$ elements, resulting in a total of $N=MK$ elements. The $M$ subarrays are deployed with arbitrary three-dimensional positions and orientations, and jointly observe the same $P$ mutually uncorrelated far-field narrowband sources. For clarity of illustration, the representative two-subarray case ($M=2$) is depicted in Fig.~\ref{fig:distributed-array-model}. Compared with a single-platform array signal model, the primary difference in the received data of a distributed array lies in the steering vector. In the next section, we will investigate the estimation scheme for the spatially distributed polarization sensitive array.

\section{PROPOSED DOA ESTIMATION SCHEME }
\label{sec:music}

\subsection{Coordinate Unification}
\label{subsec:coordinate}

In the proposed spatially distributed polarization sensitive array, each subarray defines its element positions and receiving axes in a local coordinate system, as illustrated in Fig.~\ref{fig:distributed-array-model}. It is assumed that all $M$ subarrays are synchronously calibrated in time and carrier phase, and that the subarray positions and attitudes are known and remain invariant during one estimation. Let $m\in\{1,\ldots,M\}$ index the $M$ subarrays, and let $k\in\{1,\ldots,K\}$ index the scalar receiving channels in each subarray. Each dipole element provides a single scalar output corresponding to the electric-field projection onto its sensitive axis; thus, a $K$-element subarray yields $K$ scalar outputs. To formulate a unified global receiving model, we transform the local element coordinates and receiving axes of each subarray into a common global coordinate frame.

\begin{figure}[!t]
\centering
\includegraphics[width=0.65\linewidth]{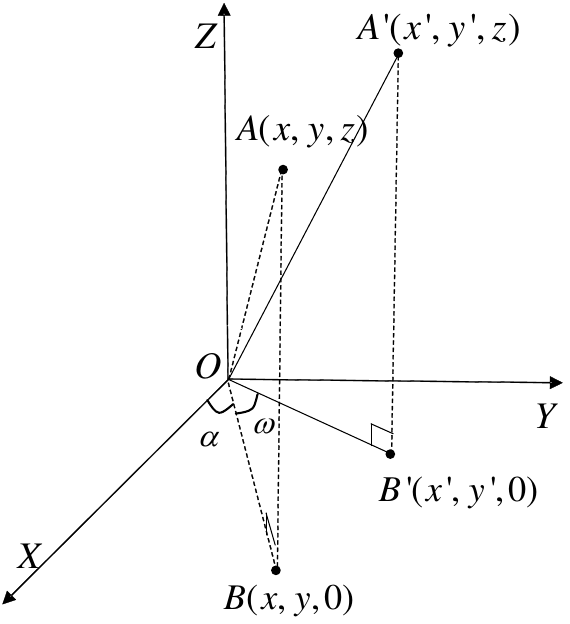}
\caption{Rotation of a three-dimensional point about the $z$-axis.}
\label{fig:point-rotation}
\end{figure}

To establish the three-dimensional coordinate transformation, Fig.~\ref{fig:point-rotation} illustrates the rotation of a point $A(x,y,z)$ about the $z$-axis to $A'(x',y',z')$, where the angle between the point and the $z$-axis remains unchanged. Let $B$ and $B'$ represent the projections of $A$ and $A'$ onto the $x$-$y$ plane, with radial distance $\lVert OB\rVert$ from the origin $O$. Then, $\alpha$ and $\omega$ denote the angles from $OX$ to $OB$ and from $OB$ to $OB'$, respectively. Accordingly, the coordinates of $A'$ are given by
\begin{equation}
  \begin{aligned}
    x'
    &=
    \lVert OB\rVert\cos(\alpha+\omega)
    =
    x\cos\omega-y\sin\omega,
    \\
    y'
    &=
    \lVert OB\rVert\sin(\alpha+\omega)
    =
    x\sin\omega+y\cos\omega,
    \\
    z'
    &=
    z.
  \end{aligned}
  \label{eq:z-axis-coordinate-rotation}
\end{equation}
Rewriting \eqref{eq:z-axis-coordinate-rotation} in matrix form yields the elementary $z$-axis rotation matrix $\bm{R}_z$, and the rotation operation is described as
\begin{equation}
  \begin{bmatrix}
    x' \\
    y' \\
    z'
  \end{bmatrix}
  =
  \bm{R}_{z}
  \begin{bmatrix}
    x \\
    y \\
    z
  \end{bmatrix}
  =
  \begin{bmatrix}
    \cos\omega  & -\sin\omega & 0 \\
    \sin\omega  &  \cos\omega & 0 \\
    0           &  0          & 1
  \end{bmatrix}
  \begin{bmatrix}
    x \\
    y \\
    z
  \end{bmatrix}.
  \label{eq:z-axis-rotation-matrix}
\end{equation}

The rotation matrices about the $x$- and $y$-axes follow analogously. Consequently, the local-to-global rotation matrix $\bm{R}_{m}\in\mathbb{R}^{3\times 3}$ of subarray $m$ is expressed as
\begin{equation}
  \begin{aligned}
    \bm{R}_{m}
    ={}&
    \begin{bmatrix}
      \cos\alpha_{m} & -\sin\alpha_{m} & 0 \\
      \sin\alpha_{m} &  \cos\alpha_{m} & 0 \\
      0          &  0          & 1
    \end{bmatrix}
    \begin{bmatrix}
      \cos\beta_{m}  & 0 & \sin\beta_{m} \\
      0          & 1 & 0 \\
      -\sin\beta_{m} & 0 & \cos\beta_{m}
    \end{bmatrix}
    \\
    &\times
    \begin{bmatrix}
      1 & 0          & 0 \\
      0 & \cos\chi_{m} & -\sin\chi_{m} \\
      0 & \sin\chi_{m} &  \cos\chi_{m}
    \end{bmatrix},
  \end{aligned}
  \label{eq:three-dimensional-rotation-matrix}
\end{equation}
where $\alpha_{m}$, $\beta_{m}$, and $\chi_{m}$ denote the Euler rotation angles about the $z$-, $y$-, and $x$-axes, respectively, with the rightmost rotation acting first. Note that these rotation angles are geometric attitude parameters of subarray $m$, distinct from the source polarization parameters.

Let $\bm{c}_{m}\in\mathbb{R}^{3}$ denote the global center of subarray $m$, and let $\bm{K}_{m}\in\mathbb{R}^{K\times3}$ collect its local antenna coordinate vectors $\bm{\rho}_{m,k}\in\mathbb{R}^3$ ($k=1,\ldots,K$) as rows:
\begin{equation}
  \bm{K}_{m}=
  \begin{bmatrix}
    \bm{\rho}_{m,1}^{\mathrm T}\\
    \vdots\\
    \bm{\rho}_{m,K}^{\mathrm T}
  \end{bmatrix}.
\end{equation}
The global coordinates of receiving elements of subarray $m$ are therefore given by
\begin{equation}
  \begin{aligned}
    \bm{\Gamma}_{m}
    &=\bm{R}_{m}\bm{K}_{m}^{\mathrm T}
    +\bm{c}_{m}\bm{1}_K^{\mathrm T}\\
    &=[\bm{r}_{m,1},\ldots,\bm{r}_{m,K}]
    \in\mathbb{R}^{3\times K},
  \end{aligned}
  \label{eq:global-coordinate-matrix}
\end{equation}
where $\bm{1}_K$ is the $K$-dimensional all-ones vector, and $\bm{r}_{m,k}=\bm{c}_{m}+\bm{R}_{m}\bm{\rho}_{m,k}$ denotes the global position of receiving element $(m,k)$.

Using the global positions in \eqref{eq:global-coordinate-matrix} together with $\bm{q}_p$ and $k_0$ defined in Section~\ref{sec:signal_model}, the $K\times K$ spatial phase matrix $\bm{\Phi}_{m,p}$ of subarray $m$ for the $p$-th source is expressed as
\begin{equation}
  \begin{aligned}
    \bm{\Phi}_{m,p}&=\bm{U}_{m,p}
    =\operatorname{diag}(u_{m,1,p},\ldots,u_{m,K,p}),\\
    u_{m,k,p}&=\exp\!\left[-\mathrm{j}k_0
    \bm{r}_{m,k}^{\mathrm T}\bm{q}_p\right].
  \end{aligned}
  \label{eq:subarray-spatial-phase}
\end{equation}
It is noted that the spatial coordinates enter only through the exponential propagation phases in $\bm{\Phi}_{m,p}$, whereas subarray attitudes affect both $\bm{\Phi}_{m,p}$ and the receiving-axis projections below.

To transform the receiving axes into the global frame, we define the auxiliary three-component electric-field mapping $\bm{\Xi}^{(3)}_{\theta_p,\phi_p}\in\mathbb{R}^{3\times 2}$ and the local $x$-$y$ selection matrix $\bm{S}_{xy}\in\mathbb{R}^{2\times 3}$ as follows
\begin{equation}
  \begin{aligned}
    \bm{\Xi}^{(3)}_{\theta_p,\phi_p}&=
    \begin{bmatrix}
      -\sin\theta_p&\cos\phi_p\cos\theta_p\\
      \cos\theta_p&\cos\phi_p\sin\theta_p\\
      0&-\sin\phi_p
    \end{bmatrix},\\
    \bm{S}_{xy}&=\begin{bmatrix}1&0&0\\0&1&0\end{bmatrix},
  \end{aligned}
\end{equation}
whose first two rows yield the $2\times2$ matrix in \eqref{eq:joint-polarization-angle-manifold}, namely, $\bm{\Xi}_{\theta_p,\phi_p}= \bm{S}_{xy}\bm{\Xi}^{(3)}_{\theta_p,\phi_p}$. Let $\bm{V}_{m}\in\mathbb{R}^{K\times2}$ contain the local receiving axes of subarray $m$, with its $k$-th row given by $[\cos\alpha_{m,k},\sin\alpha_{m,k}]$, where $\alpha_{m,k}$ denotes the orientation angle of the $k$-th dipole in the local $x$-$y$ plane of subarray $m$. The local sensitive axis $\bm{b}_{m,k}^{\mathrm{loc}}\in\mathbb{R}^3$ and its global representation $\bm{b}_{m,k}^{\mathrm{g}}\in\mathbb{R}^3$ are
\begin{equation}
  \bm{b}_{m,k}^{\mathrm{loc}}=
  \begin{bmatrix}\cos\alpha_{m,k}\\\sin\alpha_{m,k}\\0\end{bmatrix},
  \qquad
  \bm{b}_{m,k}^{\mathrm{g}}=\bm{R}_{m}\bm{b}_{m,k}^{\mathrm{loc}}.
\end{equation}
The scalar response of channel $(m,k)$ to source $p$ is
\begin{equation}
  a_{m,k,p}=u_{m,k,p}
  (\bm{b}_{m,k}^{\mathrm{g}})^{\mathrm T}
  \bm{\Xi}^{(3)}_{\theta_p,\phi_p}\bm{h}_{\gamma_p,\eta_p}.
\end{equation}
Thus, the corresponding receiving output is
\begin{equation}
  x_{m,k}(t)=\sum_{p=1}^{P}a_{m,k,p}s_p(t)+n_{m,k}(t),
\end{equation}
where $n_{m,k}(t)$ denotes the additive noise at channel $(m,k)$. For the locally planar circular subarrays considered here, stacking the $K$ channel responses yields the steering vector of subarray $m$ for the $p$-th source:
\begin{equation}
  \bm{a}_{m,p}=
  \bm{\Phi}_{m,p}\bm{V}_{m}\bm{S}_{xy}\bm{R}_{m}^{\mathrm T}
  \bm{\Xi}^{(3)}_{\theta_p,\phi_p}\bm{h}_{\gamma_p,\eta_p}.
  \label{eq:transformed-steering-vector}
\end{equation}
Here, $\bm{R}_{m}^{\mathrm T}$ rotates the global electric field into the local subarray frame, $\bm{S}_{xy}$ extracts its local $x$ and $y$ components, and each row of $\bm{V}_{m}$ projects the field onto the corresponding dipole axis. Equivalently, the global sensitive axis of channel $(m,k)$ is $\bm{R}_{m}\bm{S}_{xy}^{\mathrm T} [\cos\alpha_{m,k},\sin\alpha_{m,k}]^{\mathrm T}$.

Combining the steering vectors of all $P$ incident signals, the array manifold matrix associated with the $m$-th subarray is expressed as
\begin{equation}
  \bm{A}_m=[\bm{a}_{m,1},\ldots,\bm{a}_{m,P}]
  \in\mathbb{C}^{K\times P}.
  \label{eq:subarray-one-manifold}
\end{equation}
Consequently, stacking the manifold matrices of all $M$ subarrays yields the global manifold matrix $\bm{A}\in\mathbb{C}^{N\times P}$ of the entire distributed array:
\begin{equation}
  \bm{A}
  =
  \begin{bmatrix}
    \bm{A}_1 \\
    \vdots \\
    \bm{A}_M
  \end{bmatrix}.
  \label{eq:distributed-array-manifold}
\end{equation}

\subsection{Polarization MUSIC Algorithm}
\label{subsec:polarization-music}

For polarization sensitive arrays, the column space of $\bm{A}$ spans the signal subspace, which is orthogonal to the noise subspace. Accordingly, the classical MUSIC spatial spectrum for joint angular and polarization estimation is given by~\cite{Schmidt1986}
\begin{equation}
  P_{\mathrm{p\text{-}MUSIC}}(\theta,\phi,\gamma,\eta)
  =\frac{\|\bm D_{\theta,\phi}\bm h_{\gamma,\eta}\|_2^2}
  {\|\widehat{\bm E}_n^{\mathrm H}
  \bm D_{\theta,\phi}\bm h_{\gamma,\eta}\|_2^2},
  \label{eq:polarization-music-spectrum}
\end{equation}
where $\|\cdot\|_2$ denotes the Euclidean norm, $\widehat{\bm{E}}_{n}\in\mathbb{C}^{N\times(N-P)}$ is the noise subspace matrix obtained via eigenvalue decomposition of the sample covariance matrix, and
\begin{equation}
  \bm{D}_{\theta,\phi}=
  \begin{bmatrix}
    \bm{\Phi}_{1}(\theta,\phi)\bm{V}_1\bm{S}_{xy}\bm{R}_1^{\mathrm T}\\
    \vdots\\
    \bm{\Phi}_{M}(\theta,\phi)\bm{V}_M\bm{S}_{xy}\bm{R}_M^{\mathrm T}
  \end{bmatrix}
  \bm{\Xi}^{(3)}_{\theta,\phi}
  \in\mathbb{C}^{N\times2}.
  \label{eq:doa-dependent-matrix}
\end{equation}
Here, $\bm{\Phi}_{m}(\theta,\phi)$ is the phase matrix in \eqref{eq:subarray-spatial-phase} evaluated at the candidate direction $(\theta,\phi)$, and the full-array steering vector satisfies $\bm{a}(\theta,\phi,\gamma,\eta)= \bm{D}_{\theta,\phi}\bm{h}_{\gamma,\eta}$.

Directly evaluating \eqref{eq:polarization-music-spectrum} requires a four-dimensional spectral search over $(\theta,\phi,\gamma,\eta)$, which incurs prohibitive computational complexity. To alleviate this burden, dimension-reduced MUSIC exploits the linear dependence on $\bm{h}_{\gamma,\eta}$ to decouple the spatial parameters $(\theta,\phi)$ from the polarization parameters $(\gamma,\eta)$, reducing the four-dimensional search to a two-dimensional angular search.

For a candidate direction $(\theta,\phi)$, define the $2\times 2$ Hermitian matrices
\begin{equation}
  \begin{aligned}
    \widehat{\bm H}(\theta,\phi)
    &=\bm D_{\theta,\phi}^{\mathrm H}
    \widehat{\bm E}_{n}\widehat{\bm E}_{n}^{\mathrm H}
    \bm D_{\theta,\phi},\\
    \bm M(\theta,\phi)
    &=\bm D_{\theta,\phi}^{\mathrm H}\bm D_{\theta,\phi}.
  \end{aligned}
  \label{eq:normalized-projection-definitions}
\end{equation}
Omitting $(\theta,\phi)$ for brevity, for a full-column-rank $\bm D=\bm D_{\theta,\phi}$ (with $N-P\ge 2$), minimizing the reciprocal of \eqref{eq:polarization-music-spectrum} over $\bm h\ne\bm 0$ yields the normalized rank-reduced criterion
\begin{equation}
  f(\theta,\phi)
  =\min_{\bm h\ne\bm0}
  \frac{\bm h^{\mathrm H}\widehat{\bm H}\bm h}
  {\bm h^{\mathrm H}\bm M\bm h}
  =\lambda_{\min}\!\left(
  \bm M^{-1/2}\widehat{\bm H}\bm M^{-1/2}\right),
\end{equation}
where $\lambda_{\min}(\cdot)$ denotes the smallest eigenvalue of a Hermitian matrix. Equivalently, if $\bm Q\in\mathbb{C}^{N\times 2}$ is any orthonormal basis for the column space, then $f(\theta,\phi)=\sigma_{\min}^2(\widehat{\bm E}_n^{\mathrm H}\bm Q)$, where $\sigma_{\min}(\cdot)$ denotes the smallest singular value. The 2-D DOA estimates are obtained from the $P$ distinct highest peaks of the following spatial spectrum function:
\begin{equation}
  P_{\text{p-music}}(\theta,\phi)=\frac{1}{f(\theta,\phi)}.
  \label{eq:doa-spectrum-peak-search}
\end{equation}

\section{PERFORMANCE ANALYSIS}
\label{sec:performance}
\subsection{Derivation of the Cram\'er-Rao Bound}
\label{subsec:crb}
The stochastic CRB provides a local covariance bound for unbiased estimators under the Gaussian receiving model and regularity conditions. Under the stochastic model in Section~\ref{sec:signal_model}, $\bm s(t)\sim\mathcal{CN}(\bm0,\bm R_s)$ and $\bm n(t)\sim\mathcal{CN}(\bm0,\sigma^2\bm I_N)$ are mutually independent across $L$ independently and identically distributed (i.i.d.) snapshots. The source powers, noise variance, and geometry are assumed known, with the common reference specified in Section~\ref{subsec:coordinate}. Define the real-valued parameter vector $\bm\xi\in\mathbb{R}^{4P}$ as
\begin{equation}
  \bm\xi=[\bm\theta^{\mathrm T},\bm\phi^{\mathrm T},
  \bm\gamma^{\mathrm T},\bm\eta^{\mathrm T}]^{\mathrm T},
  \label{eq:unknown-parameter-vector}
\end{equation}
where $\bm\theta=[\theta_1,\ldots,\theta_P]^{\mathrm T}$ and $\bm\phi,\bm\gamma,\bm\eta\in\mathbb{R}^P$ are defined analogously. Using the global array manifold given in \eqref{eq:distributed-array-manifold}, the received covariance matrix is expressed as
\begin{equation}
  \bm R_x=\bm A(\bm\xi)\bm R_s\bm A^{\mathrm H}(\bm\xi)
  +\sigma^2\bm I_N.
  \label{eq:received-data-covariance}
\end{equation}
For $L$ independent complex Gaussian snapshots, the $(i,j)$-th entry of the $4P\times 4P$ FIM $\bm F$ is given by~\cite{Stoica1989}
\begin{equation}
  [\bm F]_{i,j}=L\operatorname{Re}\operatorname{Tr}\!\left(
  \bm R_x^{-1}\bm R_{x,i}\bm R_x^{-1}\bm R_{x,j}\right),
  \label{eq:fisher-information-element}
\end{equation}
where $\operatorname{Re}(\cdot)$ and $\operatorname{Tr}(\cdot)$ denote the real part and matrix trace, respectively, and $\bm R_{x,i}=\partial\bm R_x/\partial\xi_i$ represents the partial derivative of $\bm R_x$ with respect to the $i$-th entry of $\bm\xi$. The following derivatives specify how the distributed geometry enters this bound.

According to \eqref{eq:transformed-steering-vector}, write
\begin{equation}
  \begin{aligned}
    \bm C_E&=\begin{bmatrix}
      \bm{V}_1\bm S_{xy}\bm R_1^{\mathrm T}\\
      \vdots\\
      \bm{V}_M\bm S_{xy}\bm R_M^{\mathrm T}
    \end{bmatrix}\in\mathbb R^{N\times3},\\
    \bm U_p&=\operatorname{blkdiag}(\bm\Phi_{1,p},\ldots,\bm\Phi_{M,p}),\\
    \bm a_p&=\bm U_p\bm C_E\bm\Xi_p^{(3)}\bm h_p.
  \end{aligned}
  \label{eq:compact-electric-steering}
\end{equation}
Here, $\operatorname{blkdiag}(\cdot)$ forms a block-diagonal matrix from its arguments, $\bm C_E$ contains the global receiving axes, and $\bm U_p\in\mathbb{C}^{N\times N}$ contains the propagation phases evaluated at the global positions of receiving elements, i.e., $\bm r_n=\bm c_{m}+\bm R_{m}\bm\rho_{m,k}$ with $n=(m-1)K+k$. Thus, center translations affect the propagation phases, whereas subarray attitudes affect both element positions and receiving-axis projections.

Let $u\in\{\theta,\phi,\gamma,\eta\}$ index the angle and polarization parameter type, so that $u_p\in\{\theta_p,\phi_p,\gamma_p,\eta_p\}$ represents the corresponding parameter of the $p$-th source. With $\bm q_{u,p}=\partial\bm q_p/\partial u_p$, the direction partial derivatives are
\begin{equation}
  \begin{aligned}
    \bm q_{\theta,p}&=[-\sin\phi_p\sin\theta_p,
    \sin\phi_p\cos\theta_p,0]^{\mathrm T},\\
    \bm q_{\phi,p}&=[\cos\phi_p\cos\theta_p,
    \cos\phi_p\sin\theta_p,-\sin\phi_p]^{\mathrm T}.
  \end{aligned}
  \label{eq:direction-angle-derivatives}
\end{equation}
Differentiating the propagation phase yields
\begin{equation}
  \begin{aligned}
    \bm\Omega_{u,p}&=\operatorname{diag}
    \{-\mathrm j k_0\bm r_n^{\mathrm T}\bm q_{u,p}\}_{n=1}^{N},\\
    \frac{\partial\bm U_p}{\partial u_p}&=\bm\Omega_{u,p}\bm U_p.
  \end{aligned}
  \label{eq:phase-angle-derivatives}
\end{equation}
Define $\bm\Xi_p^{(3)}=\bm\Xi^{(3)}_{\theta_p,\phi_p}$ and $\bm h_p=\bm h_{\gamma_p,\eta_p}$. Their partial derivatives are
\begin{equation}
  \begin{aligned}
    \bm\Xi^{(3)}_{\theta,p}
    &=\begin{bmatrix}
      -\cos\theta_p&-\cos\phi_p\sin\theta_p\\
      -\sin\theta_p&\cos\phi_p\cos\theta_p\\
      0&0
    \end{bmatrix},\\
    \bm\Xi^{(3)}_{\phi,p}
    &=\begin{bmatrix}
      0&-\sin\phi_p\cos\theta_p\\
      0&-\sin\phi_p\sin\theta_p\\
      0&-\cos\phi_p
    \end{bmatrix},\\
    \bm h_{\gamma,p}&=[-\sin\gamma_p,
    \cos\gamma_p e^{\mathrm j\eta_p}]^{\mathrm T},\\
    \bm h_{\eta,p}&=[0,\mathrm j\sin\gamma_p e^{\mathrm j\eta_p}]^{\mathrm T}.
  \end{aligned}
  \label{eq:Xi-angle-derivatives}
\end{equation}

Thus, the model-specific steering derivatives $\bm g_{u,p}=\partial\bm a_p/\partial u_p$ are 
\begin{equation}
  \begin{aligned}
    \bm g_{\theta,p}&=\bm\Omega_{\theta,p}\bm a_p+
    \bm U_p\bm C_E\bm\Xi^{(3)}_{\theta,p}\bm h_p,\\
    \bm g_{\phi,p}&=\bm\Omega_{\phi,p}\bm a_p+
    \bm U_p\bm C_E\bm\Xi^{(3)}_{\phi,p}\bm h_p,\\
    \bm g_{\gamma,p}&=\bm U_p\bm C_E\bm\Xi^{(3)}_p\bm h_{\gamma,p},\\
    \bm g_{\eta,p}&=\bm U_p\bm C_E\bm\Xi^{(3)}_p\bm h_{\eta,p},
  \end{aligned}
  \label{eq:steering-angle-derivatives}
\end{equation}
respectively. It is seen that each angular derivative includes both the propagation-phase term and the electric-field basis term. Then, for any type of $u_p$, we have
\begin{equation}
  \frac{\partial\bm R_x}{\partial u_p}
  =\sigma_{s,p}^2(\bm g_{u,p}\bm a_p^{\mathrm H}
  +\bm a_p\bm g_{u,p}^{\mathrm H}).
  \label{eq:covariance-derivative}
\end{equation}

Define $\bm G_{u}=[\bm g_{u,1},\ldots,\bm g_{u,P}]$ and $\bm W=\bm R_x^{-1}$. Substituting \eqref{eq:covariance-derivative} into \eqref{eq:fisher-information-element} yields 
\begin{equation}
  \begin{aligned}
    \bm F_{u,v}=2L\operatorname{Re}\!\Big\{
    &(\bm G_{u}^{\mathrm H}\bm W\bm G_{v})\odot\bm O^{\mathrm T}\\
    &+\bm Q_{u}\odot\bm Q_{v}^{\mathrm T}\Big\},
  \end{aligned}
  \label{eq:fim-hadamard-form}
\end{equation}
where $\odot$ denotes the Hadamard (element-wise) product, $u,v\in\{\theta,\phi,\gamma,\eta\}$, and
\begin{equation}
  \begin{aligned}
    \bm O&=\bm R_s\bm A^{\mathrm H}\bm W\bm A\bm R_s,\\
    \bm Q_{u}&=\bm G_{u}^{\mathrm H}\bm W\bm A\bm R_s.
  \end{aligned}
  \label{eq:coupling-matrix}
\end{equation}
Both terms in \eqref{eq:fim-hadamard-form} contribute under the known-power model. The full FIM is $\bm F=[\bm F_{u,v}]\in\mathbb R^{4P\times4P}$ ordered as in \eqref{eq:unknown-parameter-vector}. At a regular locally identifiable point with nonsingular FIM, we have
\begin{equation}
  \begin{aligned}
    \operatorname{CRB}(\bm\xi)&=\bm F^{-1}.
  \end{aligned}
  \label{eq:azimuth-elevation-crb}
\end{equation}
Equivalently, by partitioning $\bm\xi$ into $\bm\zeta=[\bm\theta^{\mathrm T},\bm\phi^{\mathrm T}]^{\mathrm T}$ and $\bm\nu=[\bm\gamma^{\mathrm T},\bm\eta^{\mathrm T}]^{\mathrm T}$ with corresponding $2P\times 2P$ FIM subblocks $\bm F_{\zeta\zeta}$, $\bm F_{\zeta\nu}$, $\bm F_{\nu\zeta}$, and $\bm F_{\nu\nu}$, the Schur complement yields
\begin{equation}
  \operatorname{CRB}_{\rm DOA}=
  \left(\bm F_{\zeta\zeta}-\bm F_{\zeta\nu}
  \bm F_{\nu\nu}^{-1}\bm F_{\nu\zeta}\right)^{-1},
  \label{eq:doa-schur-bound}
\end{equation}
whenever the required blocks are nonsingular. This expression explicitly keeps the impact of unknown polarization parameters on angular estimation accuracy.

For any pair of subarrays with inter-subarray center baseline $\bm b$, e.g., $\bm b=\bm c_2-\bm c_1$ in the two-subarray case, the relative propagation phase is $\psi_{b,p}=-k_0\bm b^{\mathrm T}\bm q_p$, with sensitivity
\begin{equation}
  \bm j_{b,p}=-k_0
  [\bm b^{\mathrm T}\bm q_{\theta,p},
  \bm b^{\mathrm T}\bm q_{\phi,p}]^{\mathrm T}.
  \label{eq:review-baseline-angular-sensitivity}
\end{equation}
Therefore, the baseline orientation determines the angular direction along which the inter-subarray phase is most sensitive. Together with the receiving-axis terms in \eqref{eq:steering-angle-derivatives}, this sensitivity links the distributed geometry to its DOA bound, while the full FIM accounts for the coupling between the two angles and unknown polarization parameters when assessing a baseline configuration.

\subsection{Array Geometry Optimization Based on Particle Swarm Optimization}
\label{subsec:pso_optimization}

When each node is a UAV operating within a bounded region, different positions and attitudes of the UAVs lead to different estimation performance. Therefore, we investigate the optimal UAV formation configuration under given constraints in this section. Consider $M\geq 2$ UAVs, where each UAV is equipped with a circular conformal subarray of radius $R$ consisting of $K\geq 2$ uniformly spaced elements. Thus, the total number of receiving elements is $N=MK$. Since a common translation leaves the far-field covariance unchanged, the relative baselines $\bm b_m=\bm c_m-\bm c_1$ ($m=2,\ldots,M$) are adopted, and the centroid of the subarray centers is placed at the origin. Then, the subarray centers are given by
\begin{equation}
  \bm c_1=-\frac{1}{M}\sum_{m=2}^{M}\bm b_m,\qquad
  \bm c_m=\bm c_1+\bm b_m\quad(m\geq 2).
  \label{eq:subarray-center}
\end{equation}
With $\bm\omega_m=[\alpha_m,\beta_m,\chi_m]^{\mathrm T}$, each particle represents a geometry through
\begin{equation}
  \begin{aligned}
    \bm\kappa&=[\bm b_2^{\mathrm T},\ldots,\bm b_M^{\mathrm T},
    \bm\omega_1^{\mathrm T},\ldots,\bm\omega_M^{\mathrm T}]^{\mathrm T}
    \in\mathbb R^{D_\kappa},\\
    D_\kappa&=3(M-1)+3M.
  \end{aligned}
  \label{eq:optimization-variable}
\end{equation}
For each candidate, we use the rotation
\begin{equation}
  \bm R_m=\bm R_z(\alpha_m)\bm R_y(\beta_m)\bm R_x(\chi_m),
  \quad m=1,\ldots,M,
\end{equation}
from \eqref{eq:three-dimensional-rotation-matrix} to update both the element positions and the sensitive axes. The global positions $\bm r_i(\bm\kappa)$ determine the element separations and global aperture, expressed as
\begin{equation}
  \begin{aligned}
    d_{ij}(\bm\kappa)&=\|\bm r_i(\bm\kappa)-\bm r_j(\bm\kappa)\|_2,\\
    D_{\mathrm{ap}}(\bm\kappa)&=\max_{1\leq i<j\leq N}d_{ij}(\bm\kappa).
  \end{aligned}
  \label{eq:geometry-distance-definitions}
\end{equation}

We evaluate every candidate on the same set of $S$ single-source scenarios, partitioned into $G$ nonempty groups $\mathcal S_g$ with $S_g=|\mathcal S_g|$ and $\sum_{g=1}^{G} S_g=S$. Each scenario specifies a DOA, polarization state, signal-to-noise ratio (SNR), and snapshot count. Let $\bm F_s(\bm\kappa)$ denote the corresponding FIM in the order $[\theta,\phi,\gamma,\eta]^{\mathrm T}$. The square roots of the angular CRBs in degrees are
\begin{equation}
  \begin{aligned}
    B_{\theta,s}(\bm{\kappa})
    &=\frac{180}{\pi}
    \sqrt{[\bm F_s^{-1}(\bm{\kappa})]_{1,1}},\\
    B_{\phi,s}(\bm{\kappa})
    &=\frac{180}{\pi}
    \sqrt{[\bm F_s^{-1}(\bm{\kappa})]_{2,2}}.
  \end{aligned}
  \label{eq:design-angular-bounds}
\end{equation}
The inverse of the full FIM is used here to retain the effect introduced by the unknown polarization parameters. For a fixed reference geometry $\bm\kappa_0$ with nonsingular FIMs, the ratio of the group means is
\begin{equation}
  r_{d,g}(\bm{\kappa})=\frac{\sum_{s\in\mathcal S_g}B_{d,s}(\bm{\kappa})}
  {\sum_{s\in\mathcal S_g}B_{d,s}(\bm{\kappa}_0)},\quad d\in\{\theta,\phi\}.
\end{equation}
To account for the least favorable scenarios, we order the pointwise ratios $B_{\phi,s}(\bm\kappa)/B_{\phi,s}(\bm\kappa_0)$ in group $g$ from largest to smallest as $z_{g,(1)}\geq\cdots\geq z_{g,(S_g)}$. For a tail fraction $\rho\in(0,1]$, the mean of the largest $H_g$ ratios is
\begin{equation}
	T_{\phi,g}(\bm\kappa)=\frac{1}{H_g}\sum_{h=1}^{H_g}z_{g,(h)},
\end{equation}
where $H_g=\lceil\rho S_g\rceil$. Through combining the largest ratio of group means with the largest tail mean using a weight $\omega_{\mathrm t}\geq0$, we obtain the dimensionless elevation objective as
\begin{equation}
  J_0(\bm\kappa)=\max_{1\leq g\leq G}r_{\phi,g}(\bm\kappa)
  +\omega_{\mathrm t}\max_{1\leq g\leq G}T_{\phi,g}(\bm\kappa).
  \label{eq:pso_objective}
\end{equation}

Write $\ell_{mn}=\|\bm c_m-\bm c_n\|_2$ for the distance between centers $m$ and $n$, and $\bm n_m=\bm R_m[0,0,1]^{\mathrm T}$ for the normal to subarray $m$. The design problem is
\begin{equation}
  \begin{aligned}
    \min_{\bm\kappa\in\mathbb R^{D_\kappa}}\quad & J_0(\bm\kappa)\\
    \mathrm{s.t.}\quad
    &\mathrm{(C1)}\quad D_{\mathrm{ap}}(\bm\kappa)\leq D_{\max},\\
    &\mathrm{(C2)}\quad r_m=R,\quad m=1,\ldots,M,\\
    &\mathrm{(C3)}\quad b_{\min}\leq \ell_{mn}\leq b_{\max},\\
    &\mathrm{(C4)}\quad d_{ij}(\bm\kappa)\geq d_{\min},\quad 1\leq i<j\leq N,\\
    &\mathrm{(C5)}\quad \underline{\bm\kappa}\leq\bm\kappa\leq\overline{\bm\kappa},\\
    &\mathrm{(C6)}\quad \arccos|\bm n_m^{\mathrm T}\bm n_n|\geq\delta_{\min},\\
    &\mathrm{(C7)}\quad r_{d,g}(\bm\kappa)\leq \tau_d,\quad d\in\{\theta,\phi\}.
  \end{aligned}
  \label{eq:array_geometry_optimization}
\end{equation}
In \eqref{eq:array_geometry_optimization}, (C1)--(C4) bound the aperture, fix the local radii $r_m$, and constrain center and element separations. For two subarrays, setting $b_{\min}=b_{\max}$ fixes the baseline length. The bounds in (C5) apply componentwise. Both (C3) and (C6) apply to every pair $1\leq m<n\leq M$, with $\delta_{\min}$ the minimum angle between subarray planes. In (C7), $\tau_\theta,\tau_\phi>0$ bound the azimuth and elevation ratios in every group $g=1,\ldots,G$.

For (C3), the triangle inequality gives
\begin{equation}
  D_{\mathrm{ap}}(\bm\kappa)\leq\max_{m<n}\ell_{mn}+2R
  \leq b_{\max}+2R.
  \label{eq:aperture-baseline-bound}
\end{equation}
For elements $i$ and $j$ on distinct subarrays $m$ and $n$, we have
\begin{equation}
  d_{ij}(\bm\kappa)\geq\ell_{mn}-2R\geq b_{\min}-2R.
  \label{eq:cross-subarray-spacing-bound}
\end{equation}
The shortest chord within a uniform $K$-element circle is $2R\sin(\pi/K)$. Thus, (C3) suffices to ensure (C1) and (C4) whenever
\[
  \begin{aligned}
    D_{\max}&\geq b_{\max}+2R,\\
    d_{\min}&\leq\min\{2R\sin(\pi/K),\,b_{\min}-2R\}.
  \end{aligned}
\]
Otherwise, (C1) and (C4) are checked directly using \eqref{eq:geometry-distance-definitions}.

In each of the $N_{\mathrm{run}}$ independent runs, one of the $N_{\mathrm p}$ particles is initialized at $\bm\kappa_0$. Among the remaining particles, a fraction $\rho_{\mathrm{loc}}$ is sampled in the neighborhood of $\bm\kappa_0$, whereas the rest are uniformly drawn within the bounds in (C5). Baseline repair is then applied to all sampled particles, and geometrically infeasible samples are rejected. All initial velocities are set to $\bm v_i^0=\bm v_{\mathrm{init}}$.

PSO is employed to search the resulting nonlinear design space. For particle $i$, let $\bm{\kappa}_i^t$ and $\bm v_i^t$ denote the position and velocity at iteration $t$. The velocity update is
\begin{equation}
  \begin{aligned}
    \bm v_i^{t+1}
    ={}&w\bm v_i^t
    +c_1\bm u_{1,i}^{t}\odot
    (\bm p_i^t-\bm{\kappa}_i^t)\\
    &+c_2\bm u_{2,i}^{t}\odot
    (\bm g^t-\bm{\kappa}_i^t),
  \end{aligned}
  \label{eq:pso_update}
\end{equation}
where $w$ is the inertia weight, $c_1$ and $c_2$ are the cognitive and social learning factors, $\bm p_i^t$ is the particle's best recorded position, and $\bm g^t$ is the swarm's best recorded position. The entries of $\bm u_{1,i}^{t}$ and $\bm u_{2,i}^{t}$ are independent uniform random variables on $[0,1]$.

The candidate position is updated as
\begin{equation}
  \bm{\kappa}_i^{t+1}
  =\mathcal R\!\left(\bm{\kappa}_i^t+\bm v_i^{t+1}\right),
  \label{eq:constraint_repair}
\end{equation}
where $\mathcal R$ denotes the feasibility repair operator that first clips each component to the bounds in (C5) and then clamps each baseline length $\|\bm b_m\|_2$ to $[b_{\min},b_{\max}]$ while preserving its direction. Any zero-length baseline is replaced by $b_{\min}\bm e_0$ for a prescribed unit vector $\bm e_0$. Since this repair step adjusts only the baselines relative to subarray~1, all geometric constraints, including those among the remaining subarrays, are rechecked afterward.

Let $\mathcal F$ contain the configurations satisfying (C1)--(C6) for which every $\bm F_s$ is positive definite and has a reciprocal condition number greater than $\varepsilon_F$. The swarm ranks candidate positions by
\begin{equation}
  J(\bm{\kappa})=
  \begin{cases}
    J_0(\bm{\kappa})+P_{\rm info}(\bm{\kappa}),&
    \bm{\kappa}\in\mathcal F,
    \\[2mm]
    +\infty,&\text{otherwise}.
  \end{cases}
  \label{eq:pso_regular_objective}
\end{equation}
For penalty weight $\omega_{\mathrm p}>0$ and $[x]_+=\max\{x,0\}$, the penalty for violating (C7) is
\[
  P_{\rm info}(\bm\kappa)=
  \omega_{\mathrm p}\sum_{g=1}^{G}\sum_{d\in\{\theta,\phi\}}
  \left[\frac{r_{d,g}(\bm\kappa)}{\tau_d}-1\right]_+^2.
\]

At initialization $t=0$, the personal best position of particle $i$ is initialized as $\bm p_i^0=\bm\kappa_i^0$, and the global best position $\bm g^0$ is selected from the initial swarm by minimizing $J(\cdot)$. Then, at each iteration, the recorded best positions are updated as

\begin{equation}
  \begin{aligned}
    \bm p_i^{t+1}
    &\in
    \operatorname*{arg\,min}_{\bm z\in
    \{\bm p_i^t,\bm{\kappa}_i^{t+1}\}}J(\bm z),
    \\
    \bm g^{t+1}
    &\in
    \operatorname*{arg\,min}_{\bm z\in
    \{\bm p_1^{t+1},\ldots,\bm p_{N_{\mathrm p}}^{t+1}\}}
    J(\bm z),
  \end{aligned}
  \label{eq:pso_best_update}
\end{equation}
where the penalized score $J$ guides the swarm. At initialization and after every update, we also track the smallest $J_0$ among the candidates in $\mathcal F$ that satisfy (C7). After $T_{\max}$ iterations per run, we report the best feasible geometry found across all runs. 

\section{SIMULATION RESULTS}
\label{sec:simulation}
\begin{figure*}[!t]
	\centering
	\begin{minipage}[t]{0.3\textwidth}
		\centering
		\includegraphics[width=\linewidth]{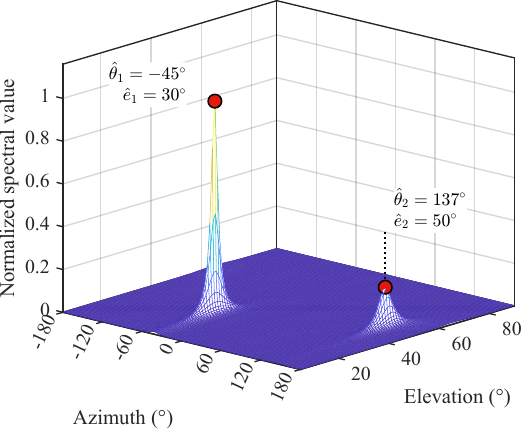}
		{\footnotesize (a) Traditional~6.}
	\end{minipage}
	\hspace{2mm}
	\begin{minipage}[t]{0.3\textwidth}
		\centering
		\includegraphics[width=\linewidth]{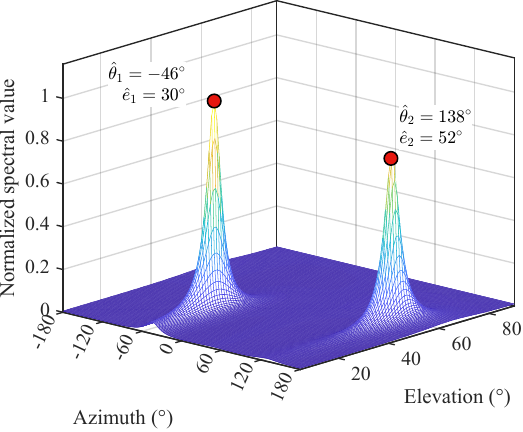}
		{\footnotesize (b) Traditional~12.}
	\end{minipage}
	\hspace{2mm}
	\begin{minipage}[t]{0.3\textwidth}
		\centering
		\includegraphics[width=\linewidth]{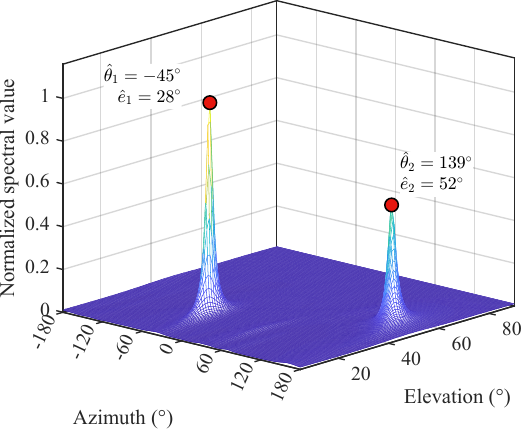}
		{\footnotesize (c) Proposed Distributed~6+6.}
	\end{minipage}
	\caption{MUSIC spatial spectra exploiting the three configurations.}
	\label{fig:music-spectrum-comparison}
\end{figure*}

Numerical simulations are conducted in this section to validate the effectiveness of the proposed framework in terms of spatial spectrum, estimation accuracy, angular resolution, and geometry optimization. In the simulations, the SNR is defined as the ratio of source power to per-channel noise variance $\sigma^2$. All channels employ identical noise powers, and the source power is identical for all the emitters. For accuracy evaluation, the empirical root mean square error (RMSE) of an angular parameter $\vartheta\in\{\theta,\phi\}$ over $N_{\mathrm{mc}}$ independent Monte Carlo trials is computed as
\begin{equation}
  \mathrm{RMSE}(\vartheta)=\sqrt{\frac{1}{N_{\mathrm{mc}}}\sum_{i=1}^{N_{\mathrm{mc}}}(\widehat{\vartheta}_i-\vartheta)^2},
\end{equation}
where $\widehat{\vartheta}_i$ is the estimate in the $i$-th trial. 

In the following simulations, we will consider three configurations, namely, Traditional~6 (single platform with a 6-element conformal array), Traditional~12 (single platform with a 12-element conformal array) and Distributed~6+6 (two platforms each with a 6-element conformal array). In addition, unless otherwise specified, all parameters are defined in the global coordinate frame, and the radius of conformal array in each subarray is $R=0.5\lambda$.

\subsection{MUSIC Spatial Spectrum Simulation}
\label{subsec:music-spectrum}

First, we compare the spatial spectra of the three configurations. Two uncorrelated signal sources are considered, with DOAs set to $(-45^{\circ},\,28^{\circ})$ and $(138^{\circ},\,52^{\circ})$ and corresponding polarization parameters $(18^{\circ},\,70^{\circ})$ and $(43^{\circ},\,115^{\circ})$, respectively. For Distributed~6+6, the two six-element subarrays are separated by a center baseline $\bm b/\lambda=[-1,\sqrt{3},0]^{\mathrm T}$ with centers $\bm c_1=-\bm b/2$ and $\bm c_2=\bm b/2$, and their three-dimensional Euler attitudes $(\alpha_{m},\beta_{m},\chi_{m})$ are set to $(45^{\circ},\,30^{\circ},\,15^{\circ})$ and $(-15^{\circ},\,0^{\circ},\,90^{\circ})$, respectively. The spatial spectra are computed at $5~\mathrm{dB}$ SNR using $100$ snapshots. The azimuth and elevation search ranges are $[-180^{\circ},180^{\circ}]$ and $[0^{\circ},85^{\circ}]$, respectively, both with a grid step of $1^{\circ}$.

Simulation results are given in Fig.~\ref{fig:music-spectrum-comparison}. It is observed from Fig.~\ref{fig:music-spectrum-comparison} that a more accurate estimation result is obtained when exploiting the proposed spatially distributed polarization sensitive array, where the spectral peaks are sharper than those of the other two traditional arrays. This improvement stems from two complementary mechanisms. One is that the inter-subarray baseline enlarges the effective spatial aperture, thus increasing the propagation-phase sensitivity $\bm{\Omega}_{u,p}\bm{a}_p$. The other is that the non-coplanar subarray attitudes diversify the global receiving axes $\bm{C}_E$ across all three Cartesian electric-field components, thus enhancing signal-noise subspace orthogonality even at moderate SNR.

\subsection{Root Mean Square Error (RMSE) Simulation}
\label{subsec:rmse-simulation}

\begin{figure}[t]
\centering
\begin{minipage}{0.4\textwidth}
\centering
\includegraphics[width=\linewidth]{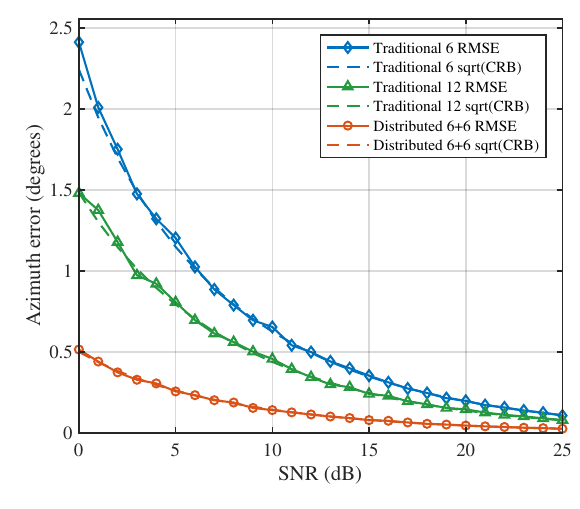}
{\footnotesize (a) Azimuth estimation.}
\end{minipage}
\hfill
\begin{minipage}{0.4\textwidth}
\centering
\includegraphics[width=\linewidth]{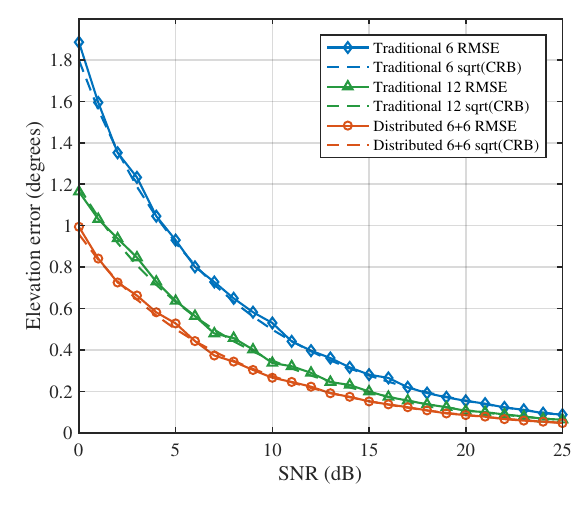}
{\footnotesize (b) Elevation estimation.}
\end{minipage}
\caption{RMSE and square-root CRB versus SNR.}
\label{fig:rmse-versus-snr}
\end{figure}

To quantitatively evaluate the improvement, we compare the empirical angle estimation RMSEs of the three configurations against their derived stochastic CRBs. Here, Distributed~6+6 adopts the same baseline $\bm b/\lambda=[-1,\sqrt{3},0]^{\mathrm T}$ and subarray attitudes as in Section~\ref{subsec:music-spectrum}. A single source is considered with DOA $(30.3^\circ,50.8^\circ)$ and polarization parameters $(27^\circ,40^\circ)$. The number of snapshots is fixed at $L=100$ for all three configurations, and the SNR varies from $0$ to $25~\mathrm{dB}$ in $1~\mathrm{dB}$ steps with $N_{\mathrm{mc}}=500$ independent Monte Carlo trials at each SNR. Note that the $1^\circ$ coarse search is followed by a local $0.05^\circ$ grid refinement and continuous refinement here in order to compute the accurate RMSE. The resulting RMSE and square-root CRB curves are plotted in Fig.~\ref{fig:rmse-versus-snr}.

Figure~\ref{fig:rmse-versus-snr}(a) and (b) show the azimuth and elevation estimation errors versus SNR, respectively. It is seen that, across all three configurations, the empirical RMSE curves closely approach their corresponding $\sqrt{\mathrm{CRB}}$ curves throughout the tested SNR range, confirming both the validity of the derived closed-form stochastic CRB in \eqref{eq:azimuth-elevation-crb} and the near-asymptotic statistical efficiency of the normalized rank-reduced MUSIC estimator. Then, although Distributed~6+6 and Traditional~12 possess the exact same total count of receiving elements, the proposed Distributed~6+6 outperforms Traditional~12 across the entire SNR range, particularly at low SNR. Physically, increasing the element count within a fixed-radius single-platform circle only increases array SNR gain without enlarging the physical aperture, whereas distributing the same 12 elements across two spatially separated subarrays introduces substantial baseline phase-gradient gain via $\bm{j}_{b,p}$. Consequently, the proposed Distributed~6+6 achieves the best accuracy.

\begin{figure}[t]
\centering
\begin{minipage}[b]{0.4\textwidth}
\centering
\includegraphics[width=\linewidth]{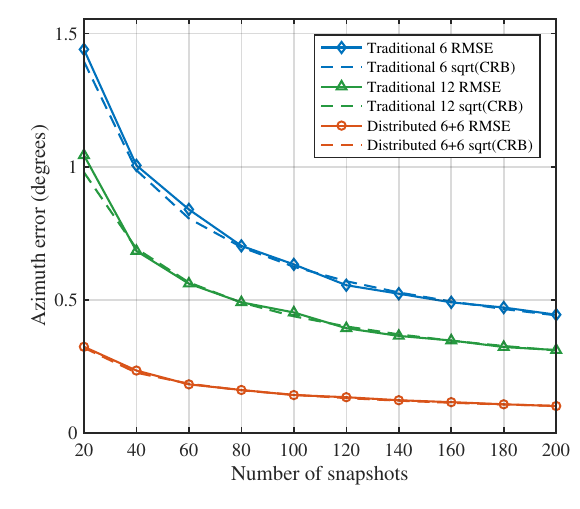}
{\footnotesize (a) Azimuth estimation.}
\end{minipage}
\hfill
\begin{minipage}[b]{0.4\textwidth}
\centering
\includegraphics[width=\linewidth]{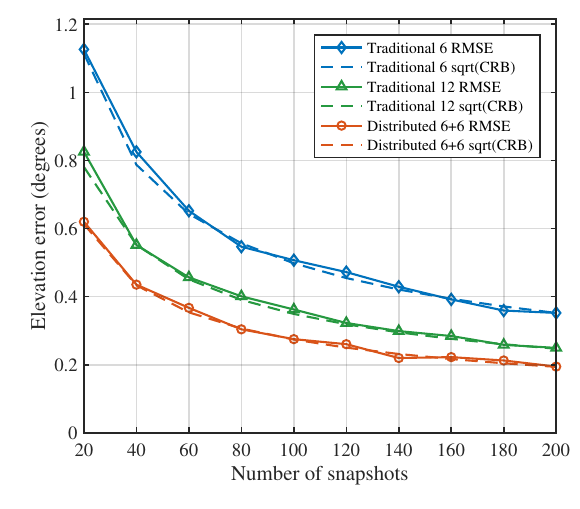}
{\footnotesize (b) Elevation estimation.}
\end{minipage}
\caption{RMSE and square-root CRB versus the number of snapshots.}
\label{fig:rmse-versus-snapshots}
\end{figure}

Next, we examine the dependence of the RMSE on the number of snapshots $L$. With all other simulation conditions remaining unchanged, $L$ is varied from $20$ to $200$ in increments of $20$ at a fixed source SNR of $10~\mathrm{dB}$. The results are presented in Fig.~\ref{fig:rmse-versus-snapshots}. It is observed that all RMSE curves decrease monotonically at the theoretical $1/\sqrt{L}$ rate matching the derived $\sqrt{\mathrm{CRB}}$, which is consistent with the linear dependence of the FIM on $L$ in \eqref{eq:fisher-information-element}. More importantly, Distributed~6+6 requires only about $20$ snapshots in azimuth and $100$ snapshots in elevation to match the estimation accuracy that Traditional~12 attains at $200$ snapshots. This substantial reduction in snapshot budget is particularly advantageous for dynamic UAV-assisted IoT sensing, where platform motion limits the coherent observation duration.

\subsection{Angular-Resolution Simulation}
\label{subsec:angular-resolution}
The angular-resolution performance is examined through the separation of two closely spaced source responses in the MUSIC spectrum. Two equal-power, mutually uncorrelated Gaussian sources share the polarization $(27^\circ,40^\circ)$ and coordinate midpoint $(30.3^\circ,50.8^\circ)$. For azimuth separation, only $\theta$ varies by $\pm\Delta/2$, while for elevation separation, only $\phi$ varies, with coordinate separations $\Delta\in\{0.1^\circ,1^\circ,2^\circ,\ldots,10^\circ\}$. Let $(\theta_1,\phi_1)$ and $(\theta_2,\phi_2)$ denote the true DOAs of the two sources, and let $(\theta_c,\phi_c)$ denote their midpoint. In this experiment, the two sources are considered to be successfully resolved if the following conditions are simultaneously satisfied
\begin{equation}
	\begin{cases}
		P_{\text{p-music}}(\theta_c,\phi_c) < P_{\text{p-music}}(\theta_1,\phi_1),\\
		P_{\text{p-music}}(\theta_c,\phi_c) < P_{\text{p-music}}(\theta_2,\phi_2),
	\end{cases}
	\label{eq:spectral-separation-event}
\end{equation}
indicating that a distinct spectral valley appears between the two true source directions. The resolution probability is defined as the percentage of successful resolution trials among all Monte Carlo trials.

To evaluate high-resolution discrimination across both azimuth and elevation under strong baseline diversity, we consider a larger $4\lambda$ center separation with a non-zero vertical baseline component for the proposed Distributed~6+6. The SNR is fixed at $25~\mathrm{dB}$, with $L=1000$ snapshots and $N_{\mathrm{mc}}=2000$ Monte Carlo trials per separation. The subarray attitudes remain $(45^\circ,30^\circ,15^\circ)$ and $(-15^\circ,0^\circ,90^\circ)$, and the baseline unit direction is randomly selected as ${\bm b}/{4\lambda}\approx[-0.0584,0.8829,-0.4658]^{\mathrm T}$.
\begin{figure}[t]
\centering
\begin{minipage}[b]{0.4\textwidth}
\centering
\includegraphics[width=\linewidth]{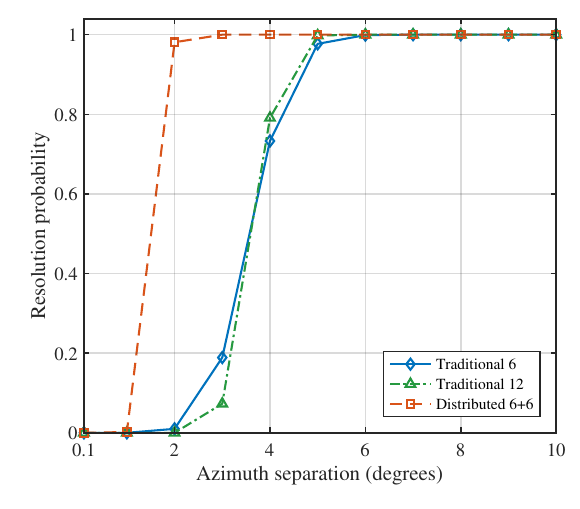}
{\footnotesize (a) Azimuth-coordinate separation.}
\end{minipage}
\begin{minipage}[b]{0.4\textwidth}
\centering
\includegraphics[width=\linewidth]{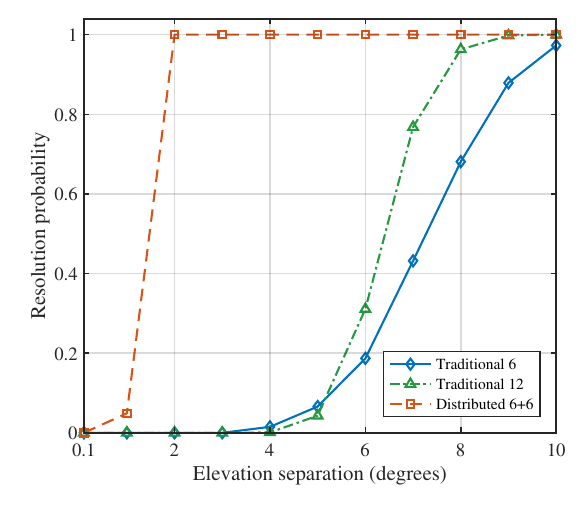}
{\footnotesize (b) Elevation-coordinate separation.}
\end{minipage}
\caption{MUSIC spectral-separation probability.}
\label{fig:angular-resolution}
\end{figure}

As shown in Fig.~\ref{fig:angular-resolution}, the resolution probability curves of Traditional 6 and Traditional 12 intersect in both angular coordinates. With a fixed physical aperture, the steering vectors of closely spaced sources remain highly correlated, making the spectral separation criterion in \eqref{eq:spectral-separation-event} sensitive to finite-snapshot fluctuations. Such fluctuations can favor Traditional 6 at small angular separations. As the separation increases, Traditional 12 exhibits a steeper transition toward successful resolution due to improved subspace estimation accuracy. Meanwhile, Distributed 6+6 achieves nearly 100\% resolution probability at a separation of \(2^\circ\) in both coordinates, demonstrating the advantage of aperture extension through distributed deployment.

\subsection{Array Geometry Optimization Results and Analysis}
\label{subsec:optimization_results}

To validate the effectiveness of the optimization method in Section~\ref{subsec:pso_optimization}, the PSO-based geometry design is applied to the proposed Distributed~6+6 configuration, with all geometric, criterion, and algorithmic parameters summarized in Table~\ref{tab:pso-settings}. With the baseline length fixed at $\|\bm b\|_2=2\lambda$, eight independent geometric degrees of freedom, i.e., two for the baseline direction and six for the subarray attitudes, remain to be optimized, while constraints (C1) and (C4) are automatically satisfied under the given settings according to \eqref{eq:aperture-baseline-bound} and \eqref{eq:cross-subarray-spacing-bound}.

\begin{table}[!t]
\centering
\caption{Geometry, design criteria, and PSO initialization for Distributed~6+6.}
\label{tab:pso-settings}
\setlength{\tabcolsep}{3pt}
\renewcommand{\arraystretch}{1.07}
\begin{tabular*}{\columnwidth}{@{\extracolsep{\fill}}ll@{}}
\toprule
\textbf{Parameter} & \textbf{Value}\\
\midrule
Array size $(M,K,N)$ and dimension $D_\kappa$ & $(2,6,12)$ and $9$\\
Radius $r_1=r_2=R$ & $0.5\lambda$\\
Aperture limit $D_{\max}$ & $3\lambda$\\
Baseline limits $(b_{\min},b_{\max})$ & $(2\lambda,2\lambda)$\\
Minimum spacing $d_{\min}$ & $0.5\lambda$\\
Components $b_j/\lambda$, $j\in\{x,y,z\}$ & $[-2,2]$\\
Attitudes $\alpha_m,\beta_m$ & $[-90^\circ,90^\circ]$\\
Attitude $\chi_m$ & $[-180^\circ,180^\circ]$\\
Minimum plane angle $\delta_{\min}$ & $30^\circ$\\
\midrule
Groups $G$ and scenarios $S$ & $2$ and $500$\\
Group sizes $S_1=S_2$ & $250$\\
Tail fraction $\rho$ and count $H_1=H_2$ & $10\%$ and $25$\\
Tail weight $\omega_{\mathrm t}$ & $0.2$\\
Ratio limits $(\tau_\theta,\tau_\phi)$ & $(1.75,1)$\\
Penalty weight $\omega_{\mathrm p}$ & $50$\\
FIM threshold $\varepsilon_F$ & $10^{-10}$\\
\midrule
Swarm size $N_{\mathrm p}$ & $64$\\
Iteration limit $T_{\max}$ & $70$\\
Inertia weight $w$ & $0.72$\\
Learning factors $(c_1,c_2)$ & $(1.45,1.45)$\\
Local sampling fraction $\rho_{\mathrm{loc}}$ & $0.5$\\
Initial velocity $\bm v_{\mathrm{init}}$ & $\bm 0$\\
Fallback direction $\bm e_0$ & $[1,0,0]^{\mathrm T}$\\
Independent runs $N_{\mathrm{run}}$ & $3$\\
\bottomrule
\end{tabular*}
\end{table}

For the $S=500$ fixed single-source design scenarios with $S_1=S_2=250$, each scenario specifies a source DOA $(\theta_s,\phi_s)$ uniformly drawn from $[15^\circ,45^\circ]\times[35^\circ,65^\circ]$ at $\mathrm{SNR}_s=20~\mathrm{dB}$ with $L_s=50$ snapshots. Group~1 fixes the polarization at $(\gamma_s,\eta_s)=(45^\circ,90^\circ)$, whereas Group~2 uniformly samples $\gamma_s\in[15^\circ,75^\circ]$ and $\eta_s\in[-180^\circ,180^\circ]$ to ensure robustness across polarization states. The balanced reference configuration $\bm\kappa_0$ used for initialization is given by $\bm b^{(0)}/\lambda\approx[-0.945,1.763,-0.017]^{\mathrm T}$, $\bm\omega_1^{(0)}\approx[56.10^\circ,36.88^\circ,33.30^\circ]^{\mathrm T}$, and $\bm\omega_2^{(0)}\approx[-20.80^\circ,34.41^\circ,129.45^\circ]^{\mathrm T}$, and all PSO runs follow the initialization and update procedure in Section~\ref{subsec:pso_optimization}.

\begin{figure}[!t]
\centering
\includegraphics[width=0.85\linewidth]{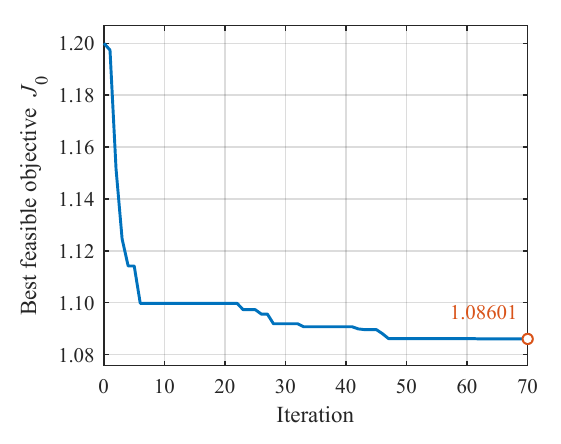}
\vspace{2mm}
\caption{Convergence curve of the PSO optimization.}
\label{fig:pso_convergence}
\end{figure}

Figure~\ref{fig:pso_convergence} illustrates the convergence curve of the dimensionless best feasible objective $J_0$ in \eqref{eq:pso_objective}. It is observed that $J_0$ decreases rapidly from its reference value of $1.20$ to approximately $1.10$ within the first $6$ iterations and stabilizes at $1.08601$ before iteration $50$, confirming fast and stable convergence.

\begin{figure}[!t]
\centering
\includegraphics[width=0.85\linewidth]{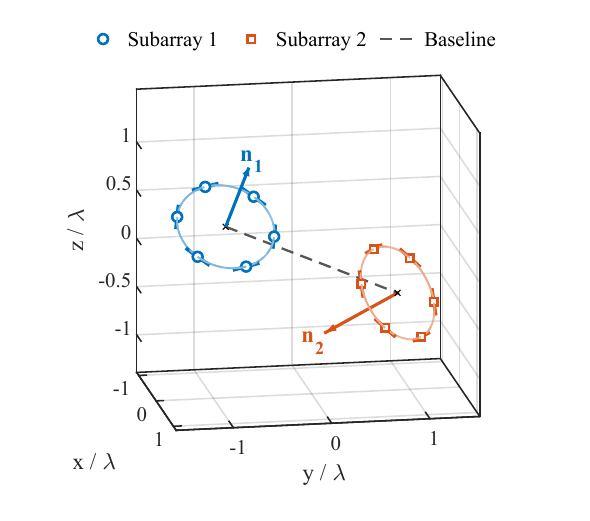}
\caption{Optimized geometry of the conformal dual-subarray configuration.}
\label{fig:optimized_geometry}
\end{figure}

The resulting optimized three-dimensional configuration is depicted in Fig.~\ref{fig:optimized_geometry}, where the arrows $\bm n_m=\bm R_m[0,0,1]^{\mathrm T}$ ($m=1,2$) represent the nonparallel subarray-plane normals satisfying (C6). Physically, since \eqref{eq:pso_objective} prioritizes elevation accuracy over $\phi\in[35^\circ,65^\circ]$ while bounding azimuth degradation via (C7), PSO tilts the fixed $2\lambda$ baseline substantially out of the $x$-$y$ plane to introduce a vertical offset, enlarging the elevation phase sensitivity $|\bm b^{\mathrm T}\bm q_{\phi,p}|$ in \eqref{eq:review-baseline-angular-sensitivity} through the vertical term $-\sin\phi_p$. Simultaneously, the nonparallel subarray attitudes diversify the global receiving axes across all three Cartesian components, mitigating polarization-projection nulls across the varied polarization states in Group~2.

\begin{figure}[t]
\centering
\begin{minipage}[b]{0.4\textwidth}
\centering
\includegraphics[width=\linewidth]{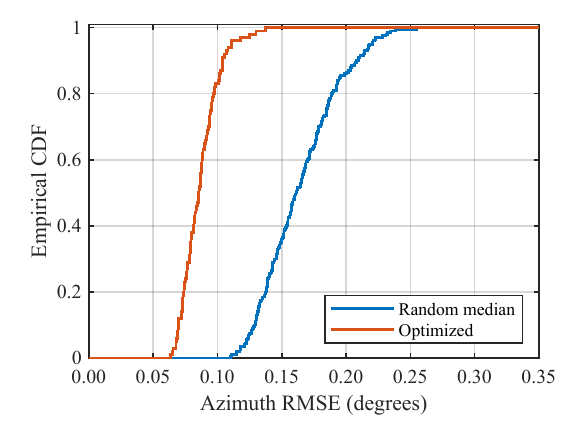}
{\footnotesize (a) CDF of azimuth RMSE.}
\end{minipage}
\begin{minipage}[b]{0.4\textwidth}
\centering
\includegraphics[width=\linewidth]{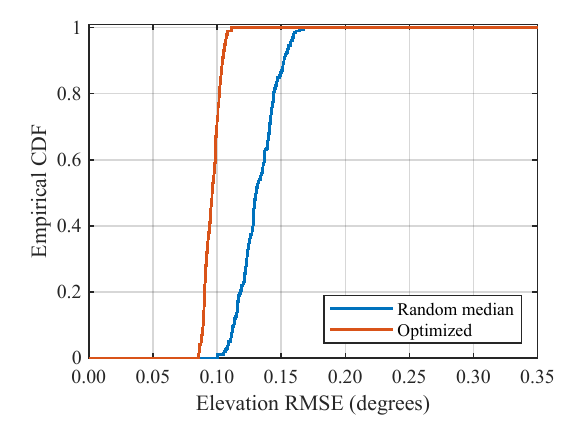}
{\footnotesize (b) CDF of elevation RMSE.}
\end{minipage}
\caption{CDF curves of DOA estimation RMSE for different array configurations.}
\label{fig:rmse-cdf}
\end{figure}

To evaluate out-of-sample generalization, $50$ random feasible configurations satisfying the same geometric constraints are generated and compared against the optimized configuration over $S_{\mathrm{test}}=100$ randomly generated incident directions uniformly distributed in $[15^\circ,45^\circ]\times[35^\circ,65^\circ]$ with fixed polarization $(45^\circ,90^\circ)$. Using $\mathrm{SNR}=20~\mathrm{dB}$ and $L=50$ snapshots, $N_{\mathrm{mc}}=500$ Monte Carlo trials are conducted in each direction. Denoting the empirical RMSE of angle $d\in\{\theta,\phi\}$ at test direction $s$ by $e_{d,s}(\bm\kappa)$, the empirical cumulative distribution function (CDF) is defined as
\begin{equation}
  \widehat F_d(r;\bm{\kappa})=
  \frac{1}{S_{\mathrm{test}}}
  \sum_{s=1}^{S_{\mathrm{test}}}
  \mathbf{1}\!\left\{e_{d,s}(\bm{\kappa})\leq r\right\},
  \quad d\in\{\theta,\phi\},
  \label{eq:empirical-cdf-rmse}
\end{equation}
where $r$ is an RMSE threshold in degrees and $\mathbf{1}\{\cdot\}$ is the indicator function. The results are shown in Fig.~\ref{fig:rmse-cdf}, where the blue curve represents the pointwise median CDF over the $50$ random feasible configurations, and the orange curve corresponds to the optimized configuration. Even under identical subarray aperture and baseline length, the median random-configuration CDF still has a gap to the optimized configuration, reflecting high sensitivity to unfavorable baseline alignments and polarization-projection nulls. In contrast, the proposed PSO-optimized configuration shifts the CDF into the low-error region. The simulation results validate the effectiveness of the proposed CRB-guided PSO optimization method.

\section{CONCLUSION}
\label{sec:conclusion}

In this paper, a spatially distributed polarization sensitive array configuration was investigated for two-dimensional DOA estimation. The established receiving model separates propagation phases from receiving-axis projections while incorporating subarray-center translations and three-dimensional attitudes. Based on the proposed model, a normalized rank-reduced MUSIC spectrum function and a geometry-explicit stochastic CRB were derived to perform two-dimensional DOA estimation and analyze theoretical performance. Furthermore, a constrained geometry-design strategy based on PSO was formulated to optimize the baseline direction and subarray attitudes while preserving local antenna installation sizes and center separation. Numerical simulation results verified that the proposed distributed architecture achieves substantially lower RMSE, reduced snapshot requirements, and finer two-source angular resolution than conventional single-platform circular arrays, while the PSO-optimized configuration significantly outperforms random feasible configurations across unseen test directions in both angular coordinates. These results validate the effectiveness of distributed deployment for cooperative sensing under local platform size constraints.

\IEEEtriggeratref{16}
\bibliographystyle{IEEEtran}
\bibliography{refs}

@ARTICLE{Naoumi2024,
  author  = {Naoumi, S. and Bazzi, A. and Bomfin, R. and Chafii, M.},
  title   = {Complex neural network based joint {AoA} and {AoD} estimation for bistatic {ISAC}},
  journal = {IEEE J. Sel. Topics Signal Process.},
  volume  = {18},
  number  = {5},
  pages   = {842--856},
  year    = {2024},
  doi     = {10.1109/JSTSP.2024.3387299}
}

@ARTICLE{Wang2023,
  author  = {Wang, L. and Ren, C. and Zheng, Z.},
  title   = {{DOA} estimation for monostatic coprime {MIMO} radar with mixed-resolution quantization},
  journal = {IEEE Trans. Veh. Technol.},
  volume  = {72},
  number  = {12},
  pages   = {16737--16741},
  year    = {2023},
  doi     = {10.1109/TVT.2023.3293135}
}

@ARTICLE{Qiu2021,
  author  = {Qiu, S. and Sheng, W. and Ma, X. and Kirubarajan, T.},
  title   = {A maximum likelihood method for joint {DOA} and polarization estimation based on manifold separation},
  journal = {IEEE Trans. Aerosp. Electron. Syst.},
  volume  = {57},
  number  = {4},
  pages   = {2481--2500},
  year    = {2021},
  doi     = {10.1109/TAES.2021.3059094}
}

@ARTICLE{Li1991,
  author  = {Li, J. and Compton, R. T.},
  title   = {Angle estimation using a polarization sensitive array},
  journal = {IEEE Trans. Antennas Propag.},
  volume  = {39},
  number  = {10},
  pages   = {1539--1543},
  year    = {1991},
  doi     = {10.1109/8.97389}
}

@ARTICLE{Friedlander2019,
  author  = {Friedlander, B.},
  title   = {Polarization sensitivity of antenna arrays},
  journal = {IEEE Trans. Signal Process.},
  volume  = {67},
  number  = {1},
  pages   = {234--244},
  year    = {2019},
  doi     = {10.1109/TSP.2018.2880708}
}

@ARTICLE{Wong2017,
  author  = {Wong, K. T. and Song, Y. and Fulton, C. J. and Khan, S. and Tam, W. Y.},
  title   = {Electrically ``long'' dipoles in a collocated/orthogonal triad---for direction finding and polarization estimation},
  journal = {IEEE Trans. Antennas Propag.},
  volume  = {65},
  number  = {11},
  pages   = {6057--6067},
  year    = {2017},
  doi     = {10.1109/TAP.2017.2748183}
}

@ARTICLE{Zheng2018,
  author  = {Zheng, G.},
  title   = {Two-dimensional {DOA} estimation for polarization sensitive array consisted of spatially spread crossed-dipole},
  journal = {IEEE Sensors J.},
  volume  = {18},
  number  = {12},
  pages   = {5014--5023},
  year    = {2018},
  doi     = {10.1109/JSEN.2018.2820168}
}

@ARTICLE{Liu2023,
  author  = {Liu, W. and Haardt, M. and Greco, M. S. and Mecklenbr{\"a}uker, C. F. and Willett, P.},
  title   = {Twenty-five years of sensor array and multichannel signal processing: A review of progress to date and potential research directions},
  journal = {IEEE Signal Process. Mag.},
  volume  = {40},
  number  = {4},
  pages   = {80--91},
  year    = {2023},
  doi     = {10.1109/MSP.2023.3258060}
}

@ARTICLE{Zhang2014,
  author  = {Zhang, X. and Chen, C. and Li, J. and Xu, D.},
  title   = {Blind {DOA} and polarization estimation for polarization sensitive array using dimension reduction {MUSIC}},
  journal = {Multidimens. Syst. Signal Process.},
  volume  = {25},
  number  = {1},
  pages   = {67--82},
  year    = {2014},
  doi     = {10.1007/s11045-012-0186-3}
}

@ARTICLE{Guo2026,
  author  = {Guo, M. and Gu, S. and Guo, L. and Yang, G.},
  title   = {{DOA} estimation exploiting compressive measurements with mixed-{ADCs}},
  journal = {IEEE Signal Process. Lett.},
  volume  = {33},
  pages   = {436--440},
  year    = {2026},
  doi     = {10.1109/LSP.2025.3645593}
}

@ARTICLE{Guo2025,
  author  = {Guo, M. and Luo, K. and Chen, H. and Liu, W.},
  title   = {Direction finding for compressed massive {MIMO} systems exploiting mixed circular and non-circular sources},
  journal = {IEEE Trans. Signal Process.},
  volume  = {73},
  pages   = {4027--4042},
  year    = {2025},
  doi     = {10.1109/TSP.2025.3620259}
}

@ARTICLE{Guo2025b,
  author  = {Guo, M. and Ma, T. and Shen, Z. and Liu, Z. and Zhou, Y. and Li, S. and Wang, J.},
  title   = {Coprime distributed array for super-resolution {DOA} estimation},
  journal = {Electronics},
  volume  = {14},
  number  = {23},
  pages   = {4562},
  year    = {2025},
  doi     = {10.3390/electronics14234562}
}

@ARTICLE{Li2025,
  author  = {Li, Y. and Xia, W. and Zhu, L. and Qu, C. and Zhou, J.},
  title   = {High resolution {DOA} estimation of coherent distributed millimeter-wave radar},
  journal = {IEEE Trans. Aerosp. Electron. Syst.},
  volume  = {61},
  number  = {3},
  pages   = {6098--6109},
  year    = {2025},
  doi     = {10.1109/TAES.2024.3525444}
}

@ARTICLE{Gao2025,
  author  = {Gao, H. and Zhang, Z. and Zhu, Q. and Chuai, J.},
  title   = {High-resolution distributed array {DOA} estimation based on phase offset recovery between subarrays},
  journal = {Phys. Commun.},
  volume  = {71},
  pages   = {102708},
  year    = {2025},
  doi     = {10.1016/j.phycom.2025.102708}
}

@CONFERENCE{See2003,
  author    = {See, C. M. S. and Nehorai, A.},
  title     = {Source localization with distributed electromagnetic component sensor array processing},
  booktitle = {Seventh International Symposium on Signal Processing and Its Applications, 2003. Proceedings.},
  year      = {2003}
}

@CONFERENCE{Monte2007,
  author    = {Monte, L. L. and Elnour, B. and Erricolo, D. and Nehorai, A.},
  title     = {Design and realization of a distributed vector sensor for polarization diversity applications},
  booktitle = {2007 International Waveform Diversity and Design Conference},
  year      = {2007},
  doi       = {10.1109/WDDC.2007.4339443}
}

@CONFERENCE{Zhang2024,
  author    = {Zhang, Y. D. and Chowdhury, M. W. T. S. and Ding, Y. and Shen, D. and Pham, K. and Blasch, E. and Chen, G.},
  title     = {{DOA} estimation exploiting distributed array with arbitrary subarray orientations},
  booktitle = {2024 IEEE Radar Conference (RadarConf24)},
  year      = {2024}
}

@CONFERENCE{Ni2025,
  author    = {Ni, P. and Guo, M.},
  title     = {{DOA} estimation based on spatially distributed polarization sensitive array},
  booktitle = {2025 17th International Conference on Signal Processing Systems (ICSPS)},
  year      = {2025},
  doi       = {10.1109/ICSPS66615.2025.11347767}
}

@ARTICLE{Schmidt1986,
  author  = {Schmidt, R. O.},
  title   = {Multiple emitter location and signal parameter estimation},
  journal = {IEEE Trans. Antennas Propag.},
  volume  = {34},
  number  = {3},
  pages   = {276--280},
  year    = {1986},
  doi     = {10.1109/TAP.1986.1143830}
}

@ARTICLE{Stoica1989,
  author  = {Stoica, P. and Nehorai, A.},
  title   = {Performance study of conditional and unconditional direction-of-arrival estimation},
  journal = {IEEE Trans. Acoust., Speech, Signal Process.},
  volume  = {38},
  number  = {10},
  pages   = {1783--1795},
  year    = {1990},
  doi     = {10.1109/29.60109}
}

@ARTICLE{Yuan2014,
  author  = {Yuan, X.},
  title   = {Coherent sources direction finding and polarization estimation with various compositions of spatially spread polarized antenna arrays},
  journal = {Signal Process.},
  volume  = {102},
  pages   = {265--281},
  year    = {2014},
  doi     = {10.1016/j.sigpro.2014.03.041}
}

@ARTICLE{WangDR2014,
  author  = {Wang, Lanmei and Yang, Le and Wang, Guibao and Chen, Zhihai and Zou, Minggao},
  title   = {Uni-Vector-Sensor Dimensionality Reduction {MUSIC} Algorithm for {DOA} and Polarization Estimation},
  journal = {Mathematical Problems in Engineering},
  volume  = {2014},
  pages   = {1--9},
  year    = {2014},
  note    = {Art. no. 682472},
  doi     = {10.1155/2014/682472}
}

@ARTICLE{Zhou2024JIOT,
  author  = {Zhou, Y. and Liu, X. and Zhai, X. and Zhu, Q. and Durrani, T. S.},
  title   = {{UAV}-enabled integrated sensing, computing, and communication for {Internet of Things}: Joint resource allocation and trajectory design},
  journal = {IEEE Internet Things J.},
  volume  = {11},
  number  = {7},
  pages   = {12717--12727},
  year    = {2024},
  doi     = {10.1109/JIOT.2023.3335937}
}

@ARTICLE{Park2025JIOT,
  author  = {Park, E. and Kim, J. and Park, S.-H. and Simeone, O. and Shamai Shitz, S.},
  title   = {Accelerating multi-{UAV} collaborative sensing data collection: A hybrid {TDMA-NOMA}-cooperative transmission in cell-free {MIMO} networks},
  journal = {IEEE Internet Things J.},
  volume  = {12},
  number  = {6},
  pages   = {7086--7099},
  year    = {2025},
  doi     = {10.1109/JIOT.2024.3492709}
}

@ARTICLE{Li2022JIOT,
  author  = {Li, J. and Zhang, Q. and Deng, W. and Tang, Y. and Zhang, X. and Wu, Q.},
  title   = {Source direction finding and direct localization exploiting {UAV} array with unknown gain-phase errors},
  journal = {IEEE Internet Things J.},
  volume  = {9},
  number  = {21},
  pages   = {21561--21569},
  year    = {2022},
  doi     = {10.1109/JIOT.2022.3181450}
}

@ARTICLE{Tian2022JIOT,
  author  = {Tian, Y. and Liu, S. and Liu, W. and Chen, H. and Dong, Z.},
  title   = {Vehicle positioning with deep learning-based direction-of-arrival estimation of incoherently distributed sources},
  journal = {IEEE Internet Things J.},
  volume  = {9},
  number  = {20},
  pages   = {20083--20095},
  year    = {2022},
  doi     = {10.1109/JIOT.2022.3171820}
}

\end{document}